\documentclass[journal]{IEEEtran}
\usepackage{amsmath,amssymb,mathtools,bm}
\usepackage{graphicx}
\usepackage{booktabs}
\usepackage{array}
\usepackage{multirow}
\usepackage{cite}
\usepackage{xcolor}
\usepackage{url}
\usepackage{enumitem}
\usepackage{balance}
\usepackage{algorithm}
\usepackage{algpseudocode}

\newtheorem{theorem}{Theorem}
\newtheorem{proposition}{Proposition}
\newtheorem{corollary}{Corollary}
\newtheorem{lemma}{Lemma}
\newtheorem{definition}{Definition}
\newtheorem{remark}{Remark}

\newcommand{\PP}{\mathbb{P}}
\newcommand{\EE}{\mathbb{E}}

\newcommand{\Fbar}{\bar F}
\newcommand{\Ps}{P_{\rm s}}
\newcommand{\jj}{\mathrm{j}}
\newcommand{\SIR}{\mathrm{SIR}}
\DeclareMathOperator{\sinc}{sinc}

\def\mh#1{{#1^\oplus}}
\def\imh#1{{#1^\ominus}}

\title{Slice Transport and Canonical Representations\\
of Wireless Meta Distributions}

\author{Sara Hadavi and Martin Haenggi,~\IEEEmembership{Fellow,~IEEE}%
\thanks{The authors are with the Department of Electrical Engineering, University of Notre Dame, Notre Dame, IN 46556 USA (e-mail: shadavi@nd.edu;mhaenggi@nd.edu).}%
}

\begin{document}
\maketitle

\begin{abstract}
The meta distribution (MD) of the signal-to-interference ratio (SIR) is the fraction of links whose conditional success probability exceeds a reliability level at an SIR threshold. We show that this function of two variables is largely one-dimensional. Normalizing each realization by its median threshold yields an exact decomposition into a geometry-dependent scale and a normalized shape. In Poisson cellular networks, the scale spans over 20 dB, whereas the normalized shapes differ by about a dB or less. We call the MD {\em transport rank one} when the threshold distributions at different reliabilities are scaled copies of one another; equivalently, one slice with a one-dimensional transport map determines the MD. A geometry-independent normalized shape (common shape) implies transport rank one. For Rayleigh fading and any point process, we derive common-shape bounds that depend on the geometry only through the conditional mean interference-to-signal ratio and become exact at high reliability. 
In the Poisson cellular models studied, the MD is within 0.08 dB of transport
rank one and can thus be approximated by transporting a single slice computable from moments.
Consequently, scale improvements yield nearly the same threshold gain at all reliability levels, whereas the threshold reduction needed for higher reliability is set mainly by the fading.
\end{abstract}


\section{Introduction}
\label{sec:intro}
\subsection{Motivation}
The standard signal-to-interference ratio (SIR) distribution averages over the spatial configuration of a wireless network as well as over fading and other channel randomness. It therefore describes ensemble performance but not the variability of the individual links. The SIR meta distribution (MD), introduced in \cite{Haenggi2016Meta}, separates these random elements by considering the distribution of the conditional success probability
\begin{equation}
  \Ps(\theta;\Phi)
  \triangleq
  \PP(\SIR>\theta\mid\Phi),
  \qquad \theta>0,
  \label{eq:Psdef}
\end{equation}
where $\Phi$ is the point process of transceiver locations, i.e., the network geometry. The MD is
\begin{equation}
  \Fbar(\theta,u)
  \triangleq
  \PP\big(\Ps(\theta;\Phi)>u\big),
  \qquad u\in[0,1].
  \label{eq:MDdef}
\end{equation}
For an ergodic model, it gives the fraction of links or users whose conditional reliability exceeds $u$ at SIR threshold $\theta$. %, under the appropriate stationary or Palm distribution.

The main analytical obstacle is that \eqref{eq:MDdef} is a distribution of a conditional probability. In many stochastic-geometry models, the moments
\begin{equation}
  M_b(\theta)
  \triangleq
  \EE[\Ps(\theta)^b]
  \label{eq:moments}
\end{equation}
are tractable through the probability generating functional (pgfl), while the distribution of $\Ps(\theta)$ is not. The original exact method therefore applies the Gil--Pelaez inversion theorem to complex moments \cite{Haenggi2016Meta,GilPelaez1951}. The widely used beta approximation matches only the first two moments, while integer-moment approaches reconstruct the fixed-$\theta$ distribution by solving a Hausdorff moment problem \cite{Haenggi2018Efficient,WangHaenggi2024Hausdorff,WangHaenggi2024Sensitivity}. These methods have become increasingly effective, but they have one common drawback:
different SIR thresholds are treated independently.

This paper asks---and answers---a different question:
\emph{How much of the complete two-dimensional MD is contained in one of its one-dimensional slices?}

\begin{figure}[t]
  \centering
  \includegraphics[width=.95\columnwidth]{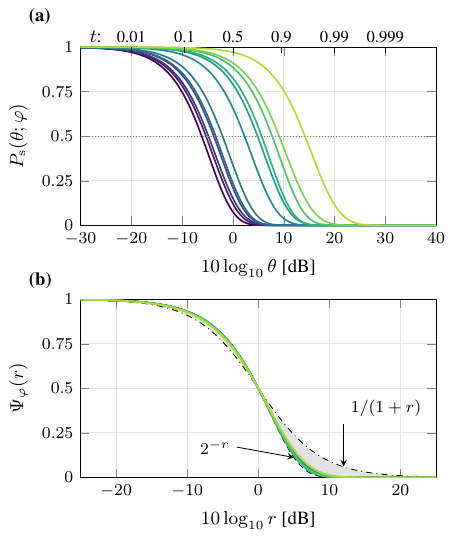}
  \caption{Conditional success probabilities of 12 realizations of the
  Poisson cellular model with Rayleigh fading and $\alpha=4$. (a) Before
  normalization, $P_{\mathrm s}(\theta;\varphi)$; % =\prod_i(1+\theta x_i)^{-1}$;
    top axis gives the scale $t=\theta/(1+\theta)$. The medians $B_\varphi$, where the curves
  cross the dotted line, range from $-6.1$ to $14.2$~dB. (b) After median
  normalization, $\Psi_\varphi(r)=P_{\mathrm s}(rB_\varphi;\varphi)$ versus the
  normalized threshold $r=\theta/B_\varphi$. The thresholds for
  reliability $0.9$ span $0.31$~dB across the realizations. The shaded
  region between $2^{-r}$ (dashed) and $1/(1+r)$ (dash-dotted) contains the
  normalized curves of every realization of every point process with Rayleigh
  fading (Cor.~\ref{cor:shape}).}
  \label{fig:intro}
\end{figure}

The motivation is the observation that the conditional success probability
curves of different realizations of the geometry often have very similar
shapes after a realization-dependent horizontal translation on the
log-threshold axis. Fig.~\ref{fig:intro} illustrates this for the Poisson
cellular model with Rayleigh fading. Before normalization, the medians of the
twelve curves span $20$~dB; after the threshold of each curve is divided by
its median $B_\Phi$, the curves nearly coincide, and their thresholds for
reliability $0.9$ differ by only $0.31$~dB. Most of the realization-to-realization
variability is thus a random scale, and the residual shape
variation is small. For Rayleigh fading, this is no coincidence: for any point
process, every normalized curve lies in the shaded region of
Fig.~\ref{fig:intro}(b) (see Cor.~\ref{cor:shape}).

Earlier results already hint at a low-dimensional structure of the MD
\cite{GantiHaenggi2016,KalamkarHaenggi2019Shift,KalamkarHaenggi2019Duality,
FengHaenggi2020Separability,Haenggi2026QCells}; Sec.~\ref{sec:connections} makes the connections precise.

\subsection{Contributions}
\begin{itemize}[leftmargin=*]
\item We show that each conditional success curve factors exactly into a
  scale and a normalized shape, $P_{\rm s}(\theta;\Phi)=\Psi_\Phi(\theta/B_\Phi)$,
  where the scale $B_\Phi$ is the conditional median SIR.
  If all
  realizations share the same shape, a property we call common shape, the MD
  is the distribution of the scale, evaluated at a reliability-dependent
  threshold (Section~\ref{sec:factorization}).
\item We introduce transport rank one, a distribution-level relaxation of
  common shape under which a single slice of the MD, at a fixed reliability
  or at a fixed threshold, together with a transport map, determines the complete MD. We give a
  test of this property based on the level curves of the MD
  (Prop.~\ref{prop:transport}, Remark~\ref{rem:intrinsic}).
\item We show that, under transport rank one, a change of the network
  geometry that preserves the shape shifts each user percentile by the same
  threshold gain at all reliability levels (Cor.~\ref{cor:gains}), whereas
  the threshold cost of higher reliability is set mainly by the fading
  (Cor.~\ref{cor:hrlimit}).
\item For Rayleigh fading and arbitrary node locations, we bound the MD by the
  MDs of two common-shape models that depend on the geometry only through the
  conditional mean interference-to-signal ratio, and we show that this ratio
  alone determines the MD at high reliability (Thm.~\ref{prop:sandwich},
  Cors.~\ref{cor:hrlimit} and~\ref{cor:shape}).
  \item Since fixed-threshold slices can be reconstructed from the standard MD
moments, we devise a method that needs one such reconstruction, plus moments
at a few further thresholds for calibration and validation
(Algorithm~\ref{alg:recipe}); at high reliability, it is far more accurate
than the beta approximation (Section~\ref{sec:results}).
\end{itemize}

Throughout the paper, $\mh x\triangleq x/(1+x)$ and $\imh x\triangleq x/(1-x)$
denote the MH (M\"obius homeomorphic) transform and its inverse \cite{Haenggi2026QCells}; thus
$t=\mh\theta$ is the MH scale.

\begin{figure*}%[t]
  \centering
  \includegraphics[width=.95\textwidth]{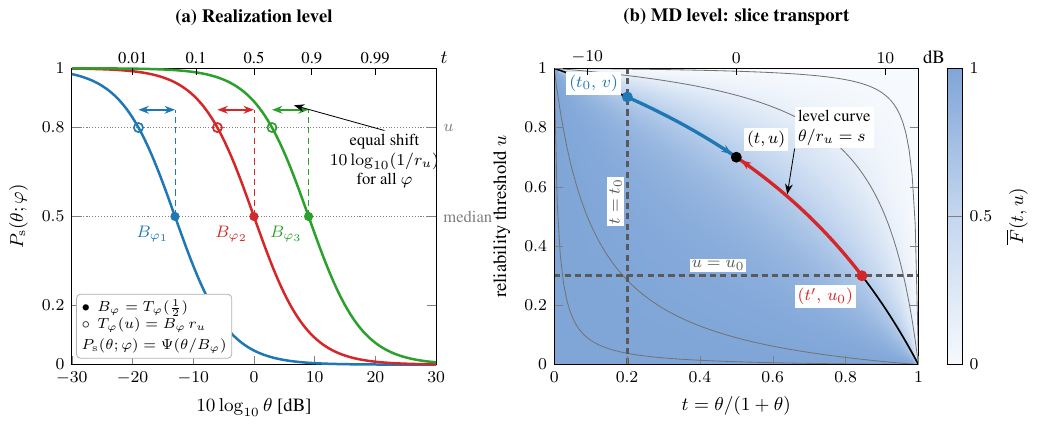}
 \caption{Slice transport under common shape, illustrated for the Hill shape
$\Psi(r)=1/(1+r)$, for which $r_u=1/\imh u$. (a)~Realization level: the
conditional success probabilities $P_{\mathrm s}(\theta;\varphi)
=\Psi(\theta/B_\varphi)$ of three realizations are translates of one another
on the $\log\theta$ axis. Filled dots mark $B_\varphi=T_\varphi(1/2)$ and
open dots $T_\varphi(0.8)=B_\varphi r_{0.8}$; their log-shift of $-6.02$~dB is
the same for every realization. (b)~MD level on the MH scale
$t=\mh\theta$. The MD is constant along the level curves
$\theta/r_u=s$ (gray). Horizontal transport (red) starts from the horizontal
reference slice $u=u_0=0.3$ and moves its point $(t',u_0)$ along the level
curve to the general point $(t,u)$; vertical transport (blue) does the same
from the vertical reference slice $\theta=\theta_0=-6$~dB, so that
$\Fbar(\theta,u)=\Fbar(\theta r_{u_0}/r_u,u_0)=\Fbar(\theta_0,v)
=\mathbb P(B_\Phi>\theta/r_u)$.}
   \label{fig:transport}
\end{figure*}

\section{Background: Moments and MD Reconstruction}
\label{sec:background}
The first moment of the conditional success probability is the standard
success probability $p_{\rm s}(\theta)\triangleq\PP(\SIR>\theta)=M_1(\theta)$,
and, generally,
\begin{equation}
  M_b(\theta)
  =b\int_0^1u^{b-1}\Fbar(\theta,u)\,du,
  \qquad b>0,
  \label{eq:momentintegral}
\end{equation}
so each fixed-$\theta$ slice is a distribution on $[0,1]$ whose moments are
the standard MD moments. By Hausdorff's theorem, the full moment sequence
$(M_b(\theta))_{b\in\mathbb{N}}$
determines the slice exactly. % finitely many moments determine it only approximately.
Three reconstruction methods are in use. Gil--Pelaez
inversion recovers $\Fbar(\theta,u)$ exactly from the complex moments
$M_{\jj t}(\theta)$ \cite{Haenggi2016Meta,GilPelaez1951}, but requires the evaluation of an
improper numerical integral for every point $(\theta,u)$. The beta
approximation matches $M_1(\theta)$ and $M_2(\theta)$ at each threshold
\cite{Haenggi2016Meta}; it is often accurate but can miss non-beta tail
structure. Hausdorff methods reconstruct $\Fbar(\theta,\cdot)$ from
$(M_b(\theta))_{b=1}^N$, with efficient transforms and bounds in
\cite{Haenggi2018Efficient,WangHaenggi2024Hausdorff} and a sensitivity
analysis in \cite{WangHaenggi2024Sensitivity}. All three treat each threshold
separately, which means they have to be applied many times for different thresholds
to construct the complete MD.

\section{Exact Geometry--Shape Factorization}
\label{sec:factorization}

\subsection{The Reliability-Indexed Threshold Process}
For $u\in(0,1)$, define the SIR threshold process as the generalized inverse
\begin{equation}
  T_\Phi(u)\triangleq\inf\{\theta>0:\Ps(\theta;\Phi)\leq u\}.
  \label{eq:Tdef}
\end{equation}
Since $\Ps(\,\cdot\,;\Phi)$ is the conditional ccdf of the SIR, it is
nonincreasing and right-continuous, so $T_\Phi(u)>\theta$ if and only if
$\Ps(\theta;\Phi)>u$. If $\Ps(\,\cdot\,;\Phi)$ is continuous,
\begin{equation}
  \Ps(T_\Phi(u);\Phi)=u,
  \label{eq:strictmono}
\end{equation}
and if it is also strictly decreasing, $T_\Phi(u)$ is its ordinary inverse.
The duality result of \cite{KalamkarHaenggi2019Duality} is the exact identity
\begin{equation}
  {
  \Fbar(\theta,u)=\PP(T_\Phi(u)>\theta).
  }
  \label{eq:duality}
\end{equation}
A horizontal MD slice (fixed $u=u_0$) is therefore the ccdf of the random threshold at
that reliability.

\subsection{Normalization at the Conditional Median}
Assuming that the conditional SIR ccdf is continuous and strictly decreasing, we  define
\begin{equation}
  B_\Phi\triangleq T_\Phi(1/2).
  \label{eq:Bdef}
\end{equation}
Any $T_\Phi(u_0)$ could serve as the scale of the conditional success curve;
the choice $u_0=1/2$ makes $B_\Phi$ the conditional median SIR.
Next we normalize the SIR by $B_\Phi$ and define %a positive random variable $R_\Phi$ conditionally on $\Phi$ through
\begin{equation}
  R_\Phi\triangleq\frac{\SIR}{B_\Phi},
  \label{eq:Rphidef}
\end{equation}
whose conditional ccdf (given $\Phi$) is
\begin{equation}
  \Psi_\Phi(r)
  \triangleq
  \PP(R_\Phi>r\mid\Phi)
  =\Ps(B_\Phi r;\Phi).
  \label{eq:PsiPhi}
\end{equation}
By construction, $\Psi_\Phi(1)=1/2$,
and every conditional success curve has the exact representation
\begin{equation}
  \Ps(\theta;\Phi)
  =\Psi_\Phi\!\left(\frac{\theta}{B_\Phi}\right).
  \label{eq:exactlocshape}
\end{equation}
The key question is how strongly the conditional law of $R_\Phi$ depends on $\Phi$.

For each reliability $u$, let
\begin{equation}
  r_u(\Phi)
  \triangleq
  \Psi_\Phi^{-1}(u).
  \label{eq:ruPhi}
\end{equation}
From \eqref{eq:strictmono} and \eqref{eq:exactlocshape}, we have
$\Psi_\Phi(T_\Phi(u)/B_\Phi)=u$. Hence the threshold process has the exact
representation
\begin{equation}
  {
  T_\Phi(u)=B_\Phi r_u(\Phi),
  }
  \label{eq:Texact}
\end{equation}
and the MD is
\begin{equation}
  {
  \Fbar(\theta,u)
  =\PP\big(B_\Phi r_u(\Phi)>\theta\big).
  }
  \label{eq:MDexact}
\end{equation}
This form separates the random scale $B_\Phi$ from the normalized residual shape encoded by $r_u(\Phi)$.

The factorization $\mathrm{SIR}=B_\Phi R_\Phi$ parallels the familiar
decomposition $r^{-\alpha}h$ of received power into a distance-dependent path
loss and a normalized fading coefficient: $B_\Phi$ is a geometry-dependent SIR
scale, the counterpart of the path loss, and $R_\Phi$ is the effective fading
of the SIR. It is normalized to median one rather than mean one, since the
conditional mean of the SIR need not exist. For noise-limited links, the
analogy is exact: with Rayleigh fading, the signal-to-noise ratio is a deterministic scale times
an exponential random variable, so $\Psi_\Phi(r)=2^{-r}$ for every link.
Unlike physical fading, however, $R_\Phi$ generally depends on $\Phi$, because
the fluctuations of the aggregate interference depend on how many interferers
contribute comparably. Common shape is precisely the hypothesis that this
effective SIR fading is geometry independent. In the single-interferer model,
for example, $R_\Phi=h_0/h_1$ does not depend on the geometry;
For Rayleigh fading, the two
bounding models in Section~\ref{sec:poissrayl}, with unfaded interference and
with a single virtual interferer, are the interference-limited cases in which
the analogy is exact.

\subsection{Common Shape}
\begin{definition}[Common shape]
\label{def:cs}
A model has common shape if there exists a deterministic ccdf $\Psi$ such
that $\Psi_\varphi(r)=\Ps(B_\varphi r;\varphi)=\Psi(r)$ for all $r>0$ and
$\mathbb P^{o}$-almost every realization $\varphi$ of the point process,
where $\mathbb P^{o}$ is the Palm distribution of the geometry seen from
the typical user.
\end{definition}

Under common shape, the normalized threshold $r_u(\Phi)$ in \eqref{eq:ruPhi} does not depend on the realization, so
$r_u(\Phi)=r_u\triangleq\Psi^{-1}(u)$, with $r_{1/2}=1$. Consequently, \eqref{eq:Texact} reduces to
\[T_\Phi(u)=B_\Phi r_u,\]
separating the threshold process into a realization-dependent scale and a common normalized shape.
Expressed in logarithms,
  $\log T_\Phi(u)=\log B_\Phi+\log r_u$, i.e.,
the
conditional success curves are translates of one another on the
$\log\theta$ axis (see Fig.~\ref{fig:transport}(a)).

Hence \eqref{eq:MDexact} reduces to
\begin{equation}
  {
  \Fbar(\theta,u)
  =\PP\!\left(B_\Phi>\frac{\theta}{r_u}\right).
  }
  \label{eq:canonical}
\end{equation}
The full MD is thus determined by two one-dimensional objects, the law of
$B_\Phi$ and the deterministic shape quantiles $r_u$; it is constant along
the level curves $\theta/r_u=\text{const}$ (Fig.~\ref{fig:transport}(b)). 

Common shape is an almost-sure property of the conditional curves, so
departures from it are measured at the level of the curves. Since the
normalization at the median is a convention, such a measure should not depend
on it. For any reference level $u_0\in(0,1)$, define the log-threshold
difference
\begin{equation}
  D_\Phi(u;u_0)\triangleq\log T_\Phi(u)-\log T_\Phi(u_0)
  =\log\frac{r_u(\Phi)}{r_{u_0}(\Phi)}.
  \label{eq:Dphi}
\end{equation}
Since $D_\Phi(u;u_0)=D_\Phi(u;1/2)-D_\Phi(u_0;1/2)$ with
$D_\Phi(u;1/2)=\log r_u(\Phi)$, common shape holds if and only if
$D_\Phi(u;u_0)$ is deterministic for all $u\in(0,1)$ and some (equivalently, every)
$u_0$. Otherwise, the spread of $D_\Phi(u;u_0)$ quantifies the departure from
common shape at each reliability level; Section~\ref{sec:results} reports it
for the Poisson cellular model.

As Section~\ref{sec:slicing} shows, the MD can have the form
\eqref{eq:canonical}, with deterministic $r_u$, even without common shape.

\subsection{Examples of Models With Common Shape}
Common shape may appear to be a strong requirement, since it constrains the
conditional success curve of every realization. It is nevertheless met
exactly by a range of standard models. A simple sufficient condition is that
the SIR factors as
$\mathrm{SIR}_\varphi=g(\varphi)\,Z$, where the distribution of the random
variable $Z$, which captures the fading, does not depend on $\varphi$. Then
$B_\varphi=g(\varphi)\operatorname{med}(Z)$ and
$\Psi(r)=\mathbb P\bigl(Z>r\operatorname{med}(Z)\bigr)$; the point process
affects only the scale and may be arbitrary.

Table~\ref{tab:cs_models} lists models of this type. Here $r_0$ and $r_i$ are
the distances to the serving and the $i$th interfering transmitter,
$x_i\triangleq(r_0/r_i)^\alpha$, and $h_0,h_1,\ldots$ are iid unit-mean
Nakagami-$m$ fading variables ($m=1$: Rayleigh).
 In the first four rows, the
$K$ interferers are at a common distance $r_1$, $c_\varphi=1/x_1$, and $\eta$
is the median of $h_0/\sum_{k=1}^K h_k$; the first three rows are the
special cases $K=1$ and/or $m=1$ of the fourth. In the remaining rows,
$D_\varphi=\sum_i x_i+r_0^\alpha W$ with noise power $W\geq0$, and $\eta_m$ is
the median of $h_0$. Setting $\sum_i x_i=0$, these rows include the classical
noise-limited single link; without fading, $\Psi$ is discontinuous and thus not invertible.
$I_x(\cdot,\cdot)$ and $\Gamma(\cdot,\cdot)$ are the regularized incomplete
beta and upper incomplete gamma functions.

\begin{table*}%[t]
\centering
\caption{Models with common shape.}
\label{tab:cs_models}
\renewcommand{\arraystretch}{1.2}
\begin{tabular}{@{}llll@{}}
\toprule
Model & $\mathrm{SIR}_\varphi$ & $B_\varphi$ & $\Psi(r)$\\
\midrule
Single interferer, Rayleigh
  & $c_\varphi h_0/h_1$ & $c_\varphi$ & $1/(1+r)$\\
Single interferer, Nakagami-$m$
  & $c_\varphi h_0/h_1$ & $c_\varphi$ & $I_{1/(1+r)}(m,m)$\\
$K$ equidistant interferers, Rayleigh
  & $c_\varphi h_0\big/\sum_{k=1}^K h_k$ & $c_\varphi\bigl(2^{1/K}-1\bigr)$
  & $\bigl(1+(2^{1/K}-1)r\bigr)^{-K}$\\
$K$ equidistant interferers, Nakagami-$m$
  & $c_\varphi h_0\big/\sum_{k=1}^K h_k$ & $c_\varphi\eta$
  & $I_{1/(1+\eta r)}(Km,m)$\\
Unfaded interference and noise, Rayleigh
  & $h_0/D_\varphi$ & $\log 2/D_\varphi$ & $2^{-r}$\\
Unfaded interference and noise, Nakagami-$m$
  & $h_0/D_\varphi$ & $\eta_m/D_\varphi$
  & $\Gamma(m,m\eta_m r)/\Gamma(m)$\\
No fading
  & $1/D_\varphi$ & $1/D_\varphi$ & $\mathbf 1\{r<1\}$\\
\bottomrule
\end{tabular}
\end{table*}

An important special case is the shape of $n$ equal Rayleigh interferers,
\begin{equation}
  \Psi_n(r)=\bigl(1+a_n r\bigr)^{-n},\qquad a_n=2^{1/n}-1,
  \label{eq:Psi_n}
\end{equation}
which satisfies $\Psi_n(1)=1/2$. It interpolates between one dominant
interferer, the Hill shape $\Psi_1(r)=1/(1+r)$, and many individually weak
interferers, $\Psi_n(r)\to2^{-r}$ as $n\to\infty$, and it coincides with the
$m=1$ case of the beta-prime family in Section~\ref{sec:ppp}. Its slope at the
origin, $-\Psi_n'(0)=\kappa(n)\triangleq n(2^{1/n}-1)$, decreases
continuously from $1$ to $\log2$ as $n$ increases.

\section{Transport Rank One and Slice Transport}
\label{sec:slicing}
\subsection{Transport Rank One}
By \eqref{eq:canonical}, under common shape the MD is constant along the
curves $\theta/r_u=\text{const}$ (Fig.~\ref{fig:transport}(b)). Each curve
meets every horizontal slice, at a fixed reliability $u_0$, and every vertical
slice, at a fixed threshold $\theta_0$, exactly once, so a single slice can be
transported along these curves to every point $(\theta,u)$. This uses only
the structure of the MD and does not require common shape of the
conditional success curves.

\begin{definition}[Transport rank one]
\label{def:rankone}
An MD is \emph{transport rank one}, or briefly rank one, if there exist a
continuous, strictly decreasing bijection $\Psi\colon(0,\infty)\to(0,1)$ with
$\Psi(1)=1/2$ and a function $F_0$ such that, for all $\theta>0$ and
$u\in(0,1)$,
\begin{equation}
  \Fbar(\theta,u)=F_0\Bigl(\frac{\theta}{r_u}\Bigr),\qquad
  r_u\triangleq\Psi^{-1}(u).
  \label{eq:rankone}
\end{equation}
\end{definition}

Since $\Fbar(\theta,u)=\PP(T_\Phi(u)>\theta)$ by \eqref{eq:duality} and
$r_{1/2}=1$, setting $u=1/2$ in \eqref{eq:rankone} gives
$F_0(x)=\PP(B_\Phi>x)$. Hence rank one means that
$T_\Phi(u)\overset{d}{=}r_uB_\Phi$ for each $u$, i.e., that the threshold
distributions at different reliabilities are scaled copies of one another.

\begin{remark}
\label{rem:rankone}
Common shape is the almost-sure identity $T_\Phi(u)=r_uB_\Phi$ for all $u$,
whereas rank one requires this identity only in distribution and for each $u$
separately: the normalized curves of individual realizations may differ.
Hence common shape with a continuous, strictly decreasing $\Psi$
implies rank one, but not conversely. For example, let $V$
be uniform on $[0,1)$, $r_u=1/\imh u$, and
$T_V(u)=r_u\exp\bigl(\varepsilon\sin(2\pi(V+u))\bigr)$ with $\varepsilon=0.1$.
Each $T_V$ is continuous and strictly decreasing, and since $(V+u)\bmod 1$ is
uniform for every $u$, the law of $T_V(u)/r_u$ does not depend on $u$, so the
MD is rank one. However, $T_V(u)/T_V(1/2)$ depends on $V$, so the
normalized curves are not common.
\end{remark}
\begin{remark}[Mellin identification]
\label{rem:mellin}
The standard success probability is
$p_{\mathrm s}(\theta)=\int_0^1\Fbar(\theta,u)\,du$. Under rank one, with
$F_0(x)=\PP(B_\Phi>x)$, this gives $p_{\mathrm s}(\theta)=\PP(B_\Phi R>\theta)$,
where $R\triangleq r_U$ for $U$ uniform on $(0,1)$ and independent of $\Phi$,
so that $\PP(R>r)=\Psi(r)$. Hence $\SIR\overset{d}{=}B_\Phi R$ with independent
factors, and, with $\mathcal M_X(s)\triangleq\EE[X^{s-1}]$,
\begin{equation}
  \mathcal M_R(s)=\frac{\mathcal M_{\SIR}(s)}{\mathcal M_{B_\Phi}(s)}
  \label{eq:Mellinratio}
\end{equation}
on any vertical strip where both transforms exist and
$\mathcal M_{B_\Phi}(s)\neq0$ \cite{SpringerThompson1966}. Where Mellin
inversion is unique, $\Psi$ is thus identified by the standard SIR
distribution and the law of $B_\Phi$. This requires only rank one; the scale
and the shapes of individual realizations may be dependent.
\end{remark}

The name \emph{transport rank one}
reflects the two characterizations established next: a single slice,
transported along the curves $\theta/r_u=\text{const}$, determines the
complete MD (Prop.~\ref{prop:transport}), and the matrix of level-curve
thresholds has rank one (Remark~\ref{rem:intrinsic}).

\subsection{Slice Transport}
\begin{proposition}[Slice transport]
\label{prop:slicetrsp}
Let $r_u$ be as in \eqref{eq:rankone}. The following are equivalent:
\begin{enumerate}
  \item[(i)] the MD is transport rank one, i.e., \eqref{eq:rankone} holds;
  \item[(ii)] $\Fbar(\theta,u)=\Fbar(\theta\,r_{u_0}/r_u,\,u_0)$
             for some (equivalently, every) $u_0\in(0,1)$ and all $(\theta,u)$;
  \item[(iii)] $\Fbar(\theta,u)
             =\Fbar\bigl(\theta_0,\Psi(\theta_0\Psi^{-1}(u)/\theta)\bigr)$
             for some (equivalently, every) $\theta_0>0$ and all $(\theta,u)$.
\end{enumerate}
\label{prop:transport}
\end{proposition}
\begin{IEEEproof}
Since $\Psi$ is a bijection from $(0,\infty)$ onto $(0,1)$, $\Psi(r_u)=u$ and
$r_{\Psi(x)}=x$. (i)$\Rightarrow$(ii), (iii) for every $u_0$ and $\theta_0$:
with $\theta'=\theta r_{u_0}/r_u$ and $v=\Psi(\theta_0r_u/\theta)$,
$\theta'/r_{u_0}=\theta_0/r_v=\theta/r_u$, so $\Fbar(\theta',u_0)$,
$\Fbar(\theta_0,v)$, and $\Fbar(\theta,u)$ all equal $F_0(\theta/r_u)$.
(ii)$\Rightarrow$(i) and (iii)$\Rightarrow$(i): with
$F_0(x)\triangleq\Fbar(xr_{u_0},u_0)$ and
$F_0(x)\triangleq\Fbar(\theta_0,\Psi(\theta_0/x))$, respectively, (ii) and
(iii) read $\Fbar(\theta,u)=F_0(\theta/r_u)$.
\end{IEEEproof}
\begin{remark}[Level curve criterion]
\label{rem:intrinsic}
Transport rank one can be characterized directly from the level curves of the
MD, without knowledge of $F_0$ or $\Psi$. Suppose that every slice
$\Fbar(\cdot,u)$ is continuous and strictly decreasing from $1$ to $0$, and let
$\theta_p(u)$ be the level curves, i.e., $\Fbar(\theta_p(u),u)=p$.

Then $\Fbar$ is transport rank one if and only if
$\theta_p(u)/\theta_p(u_0)$ does not depend on $p$, i.e.,
\begin{equation}\label{eq:additive}
  10\log_{10}\theta_p(u)=A_p+B_u
\end{equation}
for some $A_p$ and $B_u$, and $u\mapsto\theta_p(u)/\theta_p(1/2)$ is
continuous and strictly decreasing from $\infty$ to $0$.
Then $r_u=\theta_p(u)/\theta_p(1/2)$ and,
equivalently, the matrix of thresholds $\theta_p(u)$ indexed by $p$ and $u$ has
rank one.
Indeed,
\eqref{eq:rankone} gives $\theta_p(u)=r_uF_0^{-1}(p)$; conversely, if
$r_u\triangleq\theta_p(u)/\theta_p(1/2)$ does not depend on $p$, then
$\Fbar(\theta,u)=p$ if and only if $\theta/r_u=\theta_p(1/2)$, i.e.,
$\Fbar(\theta,u)=\Fbar(\theta/r_u,1/2)$, i.e., \eqref{eq:rankone} with $\Psi$ the inverse of $u\mapsto r_u$. This criterion requires neither
$F_0$ nor $\Psi$ in advance, and the departure of the level-curve matrix from
the additive form \eqref{eq:additive} measures the departure from rank one
(see Section~\ref{sec:results}).
\end{remark}
\begin{remark}
The additive form \eqref{eq:additive} has a direct operational meaning. In
$\theta_p(u)=r_uF_0^{-1}(p)$, the percentile $p$ of the links enters only
through the scale ccdf $F_0$, which reflects the geometry, and the
reliability $u$ enters only through the shape quantiles $r_u$, which mainly
reflect the fading. A change of the network that acts on only one of the two
factors therefore produces gains that depend on only one of the two
variables. A change of the fading statistics, however, generally changes
both factors, since it also moves the median SIR.
\end{remark}

\begin{corollary}[Separation of gains]
\label{cor:gains}
Let $\Fbar_1$ and $\Fbar_2$ be transport rank one with the same shape
quantiles $r_u$ and with scale ccdfs $F_{0,1}$ and $F_{0,2}$, and let
$\theta^{(1)}_p(u)$ and $\theta^{(2)}_p(u)$ be their level curves. Then the
threshold gain
\begin{equation}
  10\log_{10}\frac{\theta^{(2)}_p(u)}{\theta^{(1)}_p(u)}
  =10\log_{10}\frac{F_{0,2}^{-1}(p)}{F_{0,1}^{-1}(p)}
  \label{eq:gain}
\end{equation}
depends on the percentile $p$ but not on the reliability $u$. If, in
addition, $B^{(2)}_\Phi\overset{d}{=}G\,B^{(1)}_\Phi$ for a constant $G>0$,
the gain is $10\log_{10}G$ for all $p$ and $u$. 
Moreover, $\Fbar_2(\theta,u)\geq\Fbar_1(\theta,u)$ for all $(\theta,u)$ if and
only if $B^{(2)}_\Phi$ stochastically dominates $B^{(1)}_\Phi$.
Conversely, if
$F_{0,1}=F_{0,2}$ but the shapes differ, the gain depends on $u$ but not on
$p$.
\end{corollary}

\begin{IEEEproof}
By Remark~\ref{rem:intrinsic}, $\theta^{(i)}_p(u)=r_uF_{0,i}^{-1}(p)$, which
gives \eqref{eq:gain}. If $B^{(2)}_\Phi\overset{d}{=}G\,B^{(1)}_\Phi$, then
$F_{0,2}^{-1}(p)=G\,F_{0,1}^{-1}(p)$. With a common $F_0$ and shape quantiles
$r^{(1)}_u$ and $r^{(2)}_u$, the gain is $10\log_{10}(r^{(2)}_u/r^{(1)}_u)$.
Since $\Fbar_i(\theta,u)=F_{0,i}(\theta/r_u)$ and $\theta/r_u$ ranges over
$(0,\infty)$, $\Fbar_2\geq\Fbar_1$ everywhere if and only if
$F_{0,2}\geq F_{0,1}$.
\end{IEEEproof}

Hence, if a deployment or coordination scheme preserves the shape, its
threshold gain at a given link percentile is the same at all reliability
levels, so it suffices to evaluate it at one level, e.g., the median.
Moreover, for MDs with the same shape, a stochastically larger conditional
median SIR implies a uniformly larger MD.

If the level curves of $\Fbar_1$ and $\Fbar_2$ satisfy \eqref{eq:additive}
with common $r_u$ only up to $\epsilon_1$ and $\epsilon_2$~dB, then
\eqref{eq:gain} holds up to $\epsilon_1+\epsilon_2$~dB, e.g., $0.16$~dB for two
Poisson models (Section~\ref{sec:results}).

\subsection{Horizontal Slicing: Fixed Reliability}
Choose a reference reliability $u_0\in(0,1)$ and let
\begin{equation}
  r_{u|u_0}\triangleq\frac{r_u}{r_{u_0}} ,
  \label{eq:ru_rel}
\end{equation}
which satisfies $r_{u_2|u_0}=r_{u_2|u_1}r_{u_1|u_0}$.
By Prop.~\ref{prop:transport}(ii), if the MD is rank one, then
\begin{equation}
  \Fbar(\theta,u)=\Fbar\Bigl(\frac{\theta}{r_{u|u_0}},\,u_0\Bigr)
  \label{eq:horiz}
\end{equation}
for all $\theta>0$ and $u\in(0,1)$.
Thus, given the shape quantiles, every horizontal slice is obtained
from the reference slice by a translation of $\log r_{u|u_0}$ on the logarithmic threshold axis.

The median is the natural reference. For $u_0=1/2$, $r_{u|u_0}=r_u$, and
by Prop.~\ref{prop:transport} the reference slice is the ccdf of the
scale itself:
\begin{equation}
  \Fbar(\theta,u)=\Fbar\Bigl(\frac{\theta}{r_u},\frac12\Bigr)
  =\mathbb P\Bigl(B_\Phi>\frac{\theta}{r_u}\Bigr).
  \label{eq:horiz_median}
\end{equation}
Thus the median slice is the canonical one-dimensional form of the MD, and the
other horizontal slices are obtained by rescaling its argument.

By \eqref{eq:duality}, \eqref{eq:horiz} is equivalent to $T_\Phi(u)\overset{d}{=}r_{u|u_0}T_\Phi(u_0)$; under common shape, this holds almost surely (Remark~\ref{rem:rankone}).
Horizontal transport
requires only equality in distribution, whereas a per-user rate-control rule that rescales a
single reference threshold requires the almost-sure version.

\subsection{Vertical Slicing: Fixed SIR Threshold}
For $c>0$, define the \emph{reliability warp}
\begin{equation}
  W_c(u)\triangleq\Psi\bigl(c\,\Psi^{-1}(u)\bigr),\qquad u\in(0,1).
  \label{eq:warp}
\end{equation}
Since $\Psi$ is a continuous, strictly decreasing bijection from $(0,\infty)$
onto $(0,1)$, each $W_c$ is a continuous, strictly increasing bijection of
$(0,1)$. The warps form a one-parameter group: $W_1$ is the identity and
$W_c\circ W_{c'}=W_{cc'}$, so $W_c^{-1}=W_{1/c}$. For $c>1$, $W_c(u)<u$.

Choose a reference threshold $\theta_0>0$. By
Prop.~\ref{prop:transport}(iii), if the MD is rank one, then
\begin{equation}
  \Fbar(\theta,u)=\Fbar\bigl(\theta_0,\,W_{\theta_0/\theta}(u)\bigr)
  \label{eq:vert}
\end{equation}
for all $\theta>0$ and $u\in(0,1)$, so the vertical slice $\Fbar(\theta_0,\cdot)$,
transported by the warps $W_c$, determines the complete MD.
The point $(\theta,u)$ is mapped to $(\theta_0,v)$ with $v=W_{\theta_0/\theta}(u)$,
the unique reliability satisfying $\theta_0/r_v=\theta/r_u$, so both points lie
on the same level curve of the MD.
If $\theta_0>\theta$, then $v<u$, and vice versa: on a level curve, a higher
threshold corresponds to a lower reliability.

Since $\Fbar(\theta_0,\cdot)$ is the ccdf of $\Ps(\theta_0;\Phi)$ and $W_c$ is
strictly increasing with inverse $W_{1/c}$,
$\Fbar(\theta_0,W_{\theta_0/\theta}(u))
=\mathbb P\bigl(W_{\theta/\theta_0}(\Ps(\theta_0;\Phi))>u\bigr)$, so
\eqref{eq:vert} is equivalent to the distributional identity
\begin{equation}
  \Ps(\theta;\Phi)\overset{d}{=}
  W_{\theta/\theta_0}\bigl(\Ps(\theta_0;\Phi)\bigr),\qquad \theta>0.
  \label{eq:Ps_dist}
\end{equation}

\subsection{Tractability of the Vertical Direction}
\label{sec:tractable}
By Prop.~\ref{prop:transport}, if the MD is rank one, either kind of reference
slice, together with $\Psi$, determines the complete MD. By \eqref{eq:duality}
and \eqref{eq:MDdef}, the horizontal and vertical reference slices are
\begin{equation*}
  \Fbar(\theta,u_0)=\mathbb P\bigl(T_\Phi(u_0)>\theta\bigr),\qquad
  \Fbar(\theta_0,u)=\mathbb P\bigl(\Ps(\theta_0;\Phi)>u\bigr),
\end{equation*}
respectively, but they differ in analytical tractability.
Evaluating $T_\Phi(u_0)$ requires inverting $\Ps(\cdot\,;\Phi)$ for each
realization, and neither its distribution nor its moments are generally
available from the pgfl, so the horizontal slice typically requires simulating
and inverting the conditional success curves. In contrast, the moments of
$\Ps(\theta_0;\Phi)$ are the standard MD moments $M_b(\theta_0)$ in
\eqref{eq:momentintegral}. For many Poisson network models, these follow from
the pgfl in closed or semi-closed form, so the vertical slice can be
reconstructed by Hausdorff inversion without network simulations. This is the
basis of the method in Section~\ref{sec:recipe}.

The moments also constrain the shape. By \eqref{eq:Ps_dist}, a rank-one MD
implies
\begin{equation}
  M_b(\theta)=\mathbb E\Bigl[\bigl(W_{\theta/\theta_0}
  \bigl(\Ps(\theta_0;\Phi)\bigr)\bigr)^b\Bigr],
  \qquad \theta>0,\ b>0.
  \label{eq:moment_consistency}
\end{equation}
When $M_b(\theta)$ is available at all thresholds,
\eqref{eq:moment_consistency} provides a simulation-free test of the rank-one
property and, with $\Psi$ restricted to a low-parameter family such as
$\Psi_n$ in \eqref{eq:Psi_n}, a way to calibrate the shape at a few thresholds
$\theta\neq\theta_0$. Higher-order moments emphasize higher reliabilities,
which may be desirable in reliability-constrained applications.

\section{Network Models With Rayleigh Fading}
\label{sec:identify}

\subsection{Common-Shape Bounds}
\label{sec:poissrayl}
With Rayleigh fading, $P_{\mathrm s}(\theta;\Phi)=\prod_i(1+\theta x_i)^{-1}$,
where the $x_i$ are the relative interference powers, e.g.,
$x_i=(r_0/r_i)^\alpha$ in cellular networks. Even when the model does not
have common shape, its MD is bounded by the MDs of two models that
do. The bounds are
expressed through the \emph{conditional mean interference-to-signal ratio} (conditional MISR)
\begin{equation}
  S_\Phi\triangleq\sum_i x_i ,
  \label{eq:misr}
\end{equation}
i.e., the interference-to-signal ratio with all fading replaced by its mean;
its mean $\mathbb E[S_\Phi]$ is the MISR of \cite{Haenggi2014MISR}.

\begin{theorem}[Common-shape bounds]
\label{prop:sandwich}
Let $\mathrm{SIR}=h_0/\sum_i h_ix_i$, where the $h_i$ are iid unit-mean
exponential random variables independent of $\Phi$, the $x_i\geq0$ are
functions of $\Phi$, and $0<S_\Phi<\infty$ a.s. Then, for every point pattern
$\varphi$ with $0<S_\varphi<\infty$ and every $\theta>0$,
\begin{equation}
  e^{-\theta S_\varphi}\;\leq\;P_{\mathrm s}(\theta;\varphi)\;\leq\;
  \frac{1}{1+\theta S_\varphi},
  \label{eq:curve_sandwich}
\end{equation}
and, for all $\theta>0$ and $u\in(0,1)$,
\begin{equation}
  \mathbb P\Bigl(S_\Phi<\frac{\log(1/u)}{\theta}\Bigr)
  \;\leq\;\Fbar(\theta,u)\;\leq\;
  \mathbb P\Bigl(S_\Phi<\frac{1}{\theta\,\imh u}\Bigr).
  \label{eq:md_sandwich}
\end{equation}
Both bounds in \eqref{eq:md_sandwich} are MDs of models with common shape:
the lower bound has shape $\Psi(r)=2^{-r}$ and scale $\log2/S_\Phi$, and the
upper bound has shape $\Psi(r)=1/(1+r)$ and scale $1/S_\Phi$.
\end{theorem}

\begin{IEEEproof}
For $y_i\geq0$, expanding a finite product gives
$\prod_{i\leq n}(1+y_i)\geq1+\sum_{i\leq n}y_i$, and $1+y\leq e^y$ gives
$\prod_{i\leq n}(1+y_i)\leq\exp(\sum_{i\leq n}y_i)$. Letting $n\to\infty$ with
$y_i=\theta x_i$ yields \eqref{eq:curve_sandwich}, since
$P_{\mathrm s}(\theta;\varphi)=\prod_i(1+\theta x_i)^{-1}$. Applied to the
random $\Phi$, the upper bound in \eqref{eq:curve_sandwich} shows that
$P_{\mathrm s}(\theta;\Phi)>u$ implies $S_\Phi<1/(\theta\imh u)$, and the lower
bound shows that $S_\Phi<\log(1/u)/\theta$ implies
$P_{\mathrm s}(\theta;\Phi)>u$. Taking probabilities gives
\eqref{eq:md_sandwich}. 
Finally, $e^{-\theta S_\varphi}$ and $1/(1+\theta S_\varphi)$ equal $2^{-r}$ and
$1/(1+r)$ at $r=\theta S_\varphi/\log2$ and $r=\theta S_\varphi$, respectively,
i.e., they have these shapes with scales $\log2/S_\varphi$ and $1/S_\varphi$.
\end{IEEEproof}

The two bounding models are rows of Table~\ref{tab:cs_models}, and both
preserve the conditional mean $S_\varphi$ of the relative interference
$\sum_i h_ix_i$. The lower bound is the model with unfaded
interference (fifth row, with $D_\varphi=S_\varphi$), in which $\sum_ih_ix_i$ is replaced by its conditional mean
$S_\Phi$. The upper bound is a single-interferer model (first row) in which the entire
interference is concentrated in one Rayleigh-faded virtual interferer with
mean power $S_\Phi$. For Rayleigh desired fading, fluctuations of the
interference increase the success probability by Jensen's inequality, which
explains the ordering: among interference terms of the form $\sum_ih_ix_i$
with total mean $S_\Phi$, unfaded interference fluctuates least and a single
faded term fluctuates most.

\emph{Scope.} Thm.~\ref{prop:sandwich} holds for any point process,
stationary or not, since \eqref{eq:curve_sandwich} holds pattern by pattern
and $S_\Phi<\infty$ a.s.\ only excludes realizations with $P_{\mathrm s}\equiv0$.
This includes non-Poisson cellular models and bipolar networks (Section~\ref{sec:extensions});
only the law of $S_\Phi$ changes. The lower
bound requires Rayleigh fading only on the desired link: for any unit-mean
interferer fading, Jensen's inequality gives
$P_{\mathrm s}(\theta;\varphi)=\prod_i\mathcal L_{h}(\theta x_i)
\geq e^{-\theta S_\varphi}$,
where $\mathcal L_h(s)\triangleq\mathbb{E}[e^{-sh}]$; the upper bound holds whenever $\mathcal L_h(s)\le1/(1+s)$, e.g., for Nakagami-$m$ interferer fading with $m\ge1$.
With noise power $W$, the lower bound holds with
$S_\Phi$ replaced by $S_\Phi+Wr_0^\alpha$, but the upper bound becomes
$e^{-\theta Wr_0^\alpha}/(1+\theta S_\Phi)$, which is no longer of common-shape
form. For Nakagami-$m$ desired fading with $m>1$, the ccdf of the fading is not
convex, and a comparably sharp pair of common-shape bounds remains open.

Thm.~\ref{prop:sandwich} describes each curve through $S_\varphi$,
whereas the canonical representation normalizes it by the median $B_\varphi$.
Their product $\kappa_\varphi\triangleq B_\varphi S_\varphi$ is scale-free and
measures how concentrated the interference is: it equals $1$ for a single
interferer and tends to $\log2$ when the interference is spread over many
interferers of comparable strength. For the shapes \eqref{eq:Psi_n} of $n$
equal interferers, $\kappa=\kappa(n)$, so $\kappa_\varphi$ defines an
effective number of interferers $n_{\rm eff}$. Since
$\Psi_\varphi(r)=\prod_i(1+rB_\varphi x_i)^{-1}$,
\begin{equation}
  \kappa_\varphi=\lim_{r\downarrow0}\frac{1-\Psi_\varphi(r)}{r},
  \qquad \log2\leq\kappa_\varphi\leq1,
  \label{eq:kappa_slope}
\end{equation}
i.e., $\kappa_\varphi$ is the magnitude of the slope of $\Psi_\varphi$ at
$r=0$. The bounds follow from \eqref{eq:curve_sandwich} at
$\theta=B_\varphi$, where $P_{\mathrm s}=1/2$. 
In particular, $B_\varphi=\kappa_\varphi/S_\varphi$, so with Rayleigh fading the
conditional MISR determines the median SIR to within
$10\log_{10}(1/\log2)\approx1.59$~dB.
In terms of $\kappa_\Phi$, the
theorem bounds the threshold process as follows.

\begin{corollary}[Threshold process bounds]
\label{cor:threshold}
Under the assumptions of Thm.~\ref{prop:sandwich}, for all $u\in(0,1)$,
\begin{equation}
  \frac{\log(1/u)}{S_\Phi}\leq T_\Phi(u)\leq\frac{1}{\imh u S_\Phi},
  \;\;
  \frac{\log(1/u)}{\kappa_\Phi}\leq r_u(\Phi)\leq\frac{1}{\imh u \kappa_\Phi}.
  \label{eq:threshold_bounds}
\end{equation}
\end{corollary}

\begin{IEEEproof}
Evaluating \eqref{eq:curve_sandwich} at $\theta=T_\Phi(u)$, where
$P_{\mathrm s}(T_\Phi(u);\Phi)=u$ gives
$e^{-T_\Phi(u)S_\Phi}\leq u\leq1/(1+T_\Phi(u)S_\Phi)$, which yields the first pair
of inequalities. Dividing by $B_\Phi$ gives the second.
\end{IEEEproof}

\subsection{High-Reliability Limits and Shape Bounds}
\label{sec:hrlimit}
The MD bounds in \eqref{eq:md_sandwich} translate into bounds on its level
curves. If the cdf $F_S$ of $S_\Phi$ is continuous and strictly increasing on
$(0,\infty)$, the threshold $\theta_p(u)$ at which $\Fbar(\theta_p(u),u)=p$
satisfies
\begin{equation}
  \frac{\log(1/u)}{s_p}\;\leq\;\theta_p(u)\;\leq\;\frac{1}{\imh u\,s_p},
  \qquad s_p\triangleq F_{S}^{-1}(p).
  \label{eq:contour_sandwich}
\end{equation}
The ratio of the two bounds, $\rho(u)\triangleq1/(\imh u\log(1/u))$, does not
depend on $p$ and decreases from $\infty$ to $1$ as $u$ increases from $0$ to
$1$. Every level curve of the MD is thus determined to within the factor
$\rho(u)$: $10\log_{10}\rho(u)$ is at most $10\log_{10}(1/\log2)\approx1.59$~dB
for $u\geq1/2$, $0.23$~dB at $u=0.9$, and $0.02$~dB at $u=0.99$. 
 $\rho(u)\to1$ means that the bounds become exact at high
reliability.

\begin{corollary}[High-reliability limits]
\label{cor:hrlimit}
Under the assumptions of Thm.~\ref{prop:sandwich}, as $u\to1$,
$\Fbar\bigl((1-u)\tau,u\bigr)\to F_S(1/\tau)$ for every $\tau>0$ and
\begin{equation}
  \frac{T_\Phi(u)}{1-u}\to\frac{1}{S_\Phi},\quad
  \frac{r_u(\Phi)}{1-u}\to\frac{1}{\kappa_\Phi}\ \ \text{a.s.}
  \label{eq:hrlimit}
\end{equation}
\end{corollary}

\begin{IEEEproof}
For the first limit, 
set $\theta=(1-u)\tau$ in
\eqref{eq:md_sandwich}: the arguments $a(u)\triangleq\log(1/u)/((1-u)\tau)$
and $b(u)\triangleq1/(u\tau)$ tend to $1/\tau$ and, since $\log(1/u)>1-u$,
exceed it. Hence, for
$c\in\{a(u),b(u)\}$, $F_S(1/\tau)\leq\mathbb P(S_\Phi<c)\leq F_S(c)$, and
$F_S(c)\to F_S(1/\tau)$ by right-continuity.

The two limits \eqref{eq:hrlimit} follow from \eqref{eq:threshold_bounds},
since $\log(1/u)/(1-u)\to1$ and $1/((1-u)\imh u)=u\to1$.
\end{IEEEproof}

At high reliability, the MD is therefore asymptotically transport rank one, with $\Fbar(\theta,u)\approx F_S((1-u)/\theta)$, whether or not the model has common shape.
By Cor.~\ref{cor:hrlimit}, if $S^{(2)}_\Phi$ is stochastically
smaller than $S^{(1)}_\Phi$, then
$\lim_{u\to1}\Fbar_2((1-u)\tau,u)\geq\lim_{u\to1}\Fbar_1((1-u)\tau,u)$ for all
$\tau>0$.

The bracket \eqref{eq:contour_sandwich} also bounds the departure from rank
one for $u<1$.
\begin{corollary}[Universal rank-one approximation]
\label{cor:r1bound}
Under the assumptions of Thm.~\ref{prop:sandwich}, let $F_S$ be continuous and
strictly increasing, and let
\[
  r_u=\Bigl(\frac{\log(1/u)}{\imh u\,\log2}\Bigr)^{1/2},\qquad
  x_p=\frac{(\log2)^{1/2}}{s_p}.
\]
Then, for all $p,u\in(0,1)$,
\begin{equation}
  \Bigl|10\log_{10}\frac{\theta_p(u)}{x_p r_u}\Bigr|\leq5\log_{10}\rho(u).
  \label{eq:r1bound}
\end{equation}
\end{corollary}

\begin{IEEEproof}
By \eqref{eq:contour_sandwich}, $s_p\theta_p(u)$ lies between $\log(1/u)$ and
$1/\imh u$, whose ratio is $\rho(u)$ and whose geometric mean is
$s_px_pr_u$.
\end{IEEEproof}

Since $r_u$ is continuous and decreasing with $r_{1/2}=1$, it is the quantile
function of a valid shape, so for $u\geq u_{\min}$ the MD is within
$5\log_{10}\rho(u_{\min})$~dB of transport rank one for any point process:
$0.80$~dB for $u_{\min}=1/2$, $0.12$~dB for $u_{\min}=0.9$, and
$0.011$~dB for $u_{\min}=0.99$.

Thm.~\ref{prop:sandwich} also bounds the normalized curves
$\Psi_\varphi(r)=P_{\mathrm s}(rB_\varphi;\varphi)$ themselves, uniformly over
all point patterns. 
\begin{corollary}[Shape bounds]
\label{cor:shape}\label{cor:kappa}
Under the assumptions of Thm.~\ref{prop:sandwich}, for every point
pattern $\varphi$ with $0<S_\varphi<\infty$,
\begin{equation}
  \min\Bigl\{2^{-r},\frac1{1+r}\Bigr\}\leq\Psi_\varphi(r)\leq
  \max\Bigl\{2^{-r},\frac1{1+r}\Bigr\},\quad r>0,
  \label{eq:shape_lens}
\end{equation}
with $2^{-r}$ the upper bound for $r\leq1$ and the lower bound for $r\geq1$.
Equivalently, for $u\in[1/2,1)$,
\begin{equation}
  \frac{1}{\imh u}\leq r_u(\varphi)\leq\log_2\frac1u ,
  \label{eq:ru_lens}
\end{equation}
and the inequalities are reversed for $u\in(0,1/2]$. 
\end{corollary}

\begin{IEEEproof}
Write $B=B_\varphi$ and $a_i=\log(1+Bx_i)\geq0$. By the definition of the
median, $\sum_ia_i=\log2$, and
\[
  -\log\Psi_\varphi(r)=\sum_ig_r(a_i),\qquad
  g_r(a)\triangleq\log\bigl(1+r(e^a-1)\bigr).
\]
The function $g_r$ is continuous and increasing on $[0,\infty)$, with
$g_r(0)=0$, $g_r'(0)=r$, and
$g_r''(a)=r(1-r)e^a/(1+r(e^a-1))^2$, so it is concave for $r\geq1$ and convex
for $r\leq1$. Let $r\geq1$. A concave function with $g_r(0)=0$ is
subadditive, so $\sum_{i\leq n}g_r(a_i)\geq g_r\bigl(\sum_{i\leq n}a_i\bigr)$
for every $n$, and letting $n\to\infty$ gives
$\sum_ig_r(a_i)\geq g_r(\log2)=\log(1+r)$ by the continuity of $g_r$. It also
lies below its tangent at $0$, so $\sum_ig_r(a_i)\leq r\sum_ia_i=r\log2$.
Hence $2^{-r}\leq\Psi_\varphi(r)\leq1/(1+r)$. For $r\leq1$, $g_r$ is convex,
hence superadditive and above its tangent at $0$. Since $g_r$ is increasing,
$\sum_{i\leq n}g_r(a_i)\leq g_r\bigl(\sum_{i\leq n}a_i\bigr)\leq g_r(\log2)$
for every $n$, so $\sum_ig_r(a_i)\leq\log(1+r)$, and
$\sum_ig_r(a_i)\geq r\log2$. Hence $1/(1+r)\leq\Psi_\varphi(r)\leq2^{-r}$.
This proves \eqref{eq:shape_lens}, and \eqref{eq:ru_lens} follows by
inverting the three decreasing functions at level $u$.
\end{IEEEproof}

The bounding shapes are those of the two models in Thm.~\ref{prop:sandwich}
in median-normalized form, both passing through $(1,1/2)$, as illustrated in
Fig.~\ref{fig:intro}(b). By \eqref{eq:ru_lens}, for any point process and
$u\in[1/2,1)$, $\log r_u(\varphi)=D_\varphi(u;1/2)$ lies in a deterministic
interval of width $-\log\bigl(\rho(u)\log2\bigr)$, corresponding to $1.36$~dB
at $u=0.9$, $1.57$~dB at $u=0.99$, and $1.59$~dB as $u\to1$. Unlike the
bounds \eqref{eq:contour_sandwich} on the level curves of the MD, the
logarithmic width of this interval does not vanish at high reliability.
Whether it is attained, and how close the MD nevertheless is to rank one, is
determined next for the Poisson cellular model.

\subsection{Poisson Cellular Networks}
\label{sec:poisson}
For the Poisson cellular model with nearest-base-station association and path loss
$r^{-\alpha}$, $\alpha>2$, the relative interference powers satisfy $x_i<1$. Let
$\delta\triangleq 2/\alpha$.

\begin{theorem}[Non-degeneracy of the shape]
\label{prop:nondegenerate}
For the Poisson cellular model with Rayleigh fading and $\alpha>2$, the
normalized slope $\kappa_\Phi$ in \eqref{eq:kappa_slope}
satisfies $\log2<\kappa_\Phi<1$ a.s., and for every $\varepsilon>0$,
\begin{equation}
  \mathbb P\bigl(\kappa_\Phi>1-\varepsilon\bigr)>0,\quad
  \mathbb P\bigl(\kappa_\Phi<\log2+\varepsilon\bigr)>0 .
  \label{eq:kappa_support}
\end{equation}
Hence $\kappa_\Phi$ is not a.s.\ constant, the model does not have common
shape, and the bounds on $\kappa_\varphi$ in \eqref{eq:kappa_slope} cannot be improved.
\end{theorem}

\begin{IEEEproof}
\emph{Strict bounds.} By the definition of the median
$B=B_\Phi$, we have $\prod_i(1+Bx_i)=2$. Since there are infinitely many interferers
with $x_i>0$ a.s., $\prod_i(1+Bx_i)>1+B\sum_ix_i$ and
$\sum_i\log(1+Bx_i)<B\sum_ix_i$, so $1+\kappa_\Phi<2$ and
$\log 2<\kappa_\Phi$.

\emph{Two deterministic estimates.} Order the interferers so that
$x_1\geq x_2\geq\cdots$. First, if $\sum_{i\geq2}x_i\leq\varepsilon x_1$,
then $1+y\leq e^y$ and $Bx_1\leq\kappa_\Phi\leq1$ give
$2\leq(1+Bx_1)\,e^{\varepsilon Bx_1}\leq(1+Bx_1)\,e^{\varepsilon}$, so
\begin{equation}
  \kappa_\Phi\geq Bx_1\geq2e^{-\varepsilon}-1\geq1-2\varepsilon .
  \label{eq:kappa_hi}
\end{equation}
Second, if $x_1\leq\varepsilon S_\Phi$, then $\log(1+y)\geq y-y^2/2$ and
$\sum_ix_i^2\leq x_1S_\Phi$ give
$\log2\geq\kappa_\Phi-B^2x_1S_\Phi/2\geq\kappa_\Phi-\varepsilon
\kappa_\Phi^2/2$, so
\begin{equation}
  \kappa_\Phi\leq\log2+\varepsilon/2.
  \label{eq:kappa_lo}
\end{equation}

\emph{Both configurations have positive probability.} Let
$\Gamma_k=\lambda\pi r_k^2$, $k\geq0$, be the arrival times of a unit-rate
Poisson process on $\mathbb R^+$, 
so that $x_i=(\Gamma_0/\Gamma_i)^{1/\delta}$. Since $B_\Phi$ scales inversely
with the $x_i$, $\kappa_\Phi$ depends only on the ratios
$x_i/x_1=(\Gamma_1/\Gamma_i)^{1/\delta}$, $i\geq1$. Conditioned on
$\Gamma_1=g$, the points $\{\Gamma_i\}_{i\geq2}$ form a unit-rate Poisson
process on $(g,\infty)$.

For \eqref{eq:kappa_hi}, fix $b>1$ and let $A$ be the event that
$\Gamma_1\leq1$, that no $\Gamma_i$ falls in $(\Gamma_1,b\Gamma_1]$, and that
$\sum_{\Gamma_i>b\Gamma_1}(\Gamma_1/\Gamma_i)^{1/\delta}\leq\varepsilon$. Given
$\Gamma_1=g\leq1$, the empty interval has probability
$e^{-(b-1)g}\geq e^{-(b-1)}$, and, independently, the sum has mean
\[
  \int_{bg}^{\infty}\Bigl(\frac gt\Bigr)^{1/\delta}dt
  =g\,\imh\delta\,b^{1-1/\delta}
  \leq\imh\delta\,b^{1-1/\delta},
\]
which tends to $0$ as $b\to\infty$ because $\delta<1$. Choosing $b$ such that
this mean is at most $\varepsilon/2$, Markov's inequality gives
$\mathbb P(A)\geq e^{-(b-1)}\,\mathbb P(\Gamma_1\leq1)/2>0$. On $A$,
$\sum_{i\geq2}x_i\leq\varepsilon x_1$.

For \eqref{eq:kappa_lo}, let $N\geq2^{1/\delta}/\varepsilon$ and let $A'$ be
the event that exactly one point of the process lies in $[0,1)$ and at least
$N$ lie in $[1,2]$; clearly $\mathbb P(A')>0$. On $A'$,
$\Gamma_1,\dots,\Gamma_N\in[1,2]$, so $x_i/x_1\geq2^{-1/\delta}$ for
$i\leq N$, hence $S_\Phi\geq N2^{-1/\delta}x_1$, i.e.,
$x_1\leq\varepsilon S_\Phi$.

Applying the first case with $\varepsilon/3$ and the second with
$\varepsilon$ gives \eqref{eq:kappa_support}.

By \eqref{eq:kappa_slope}, common shape would imply that $\kappa_\Phi$ is a.s.~constant,
contradicting \eqref{eq:kappa_support} for $\varepsilon<(1-\log2)/2$.
\end{IEEEproof}

The two configurations in the proof approach the single-interferer and
unfaded-interference models of Thm.~\ref{prop:sandwich}. The Poisson property
is used only to guarantee that both occur with positive probability, so the
conclusion holds for any point process with this property.

\begin{remark}[Realization level versus MD level]
\label{rem:curve_vs_md}
By Cor.~\ref{cor:hrlimit}, $r_u(\Phi)\sim(1-u)/\kappa_\Phi$ as $u\to1$, so by
Thm.~\ref{prop:nondegenerate} the high-reliability margins $r_u(\Phi)$ of
individual realizations spread over the full factor $1/\log2$, i.e.,
$1.59$~dB, however close $u$ is to one: the limiting width of the interval at
the end of Section~\ref{sec:hrlimit} is attained. In contrast, the MD converges
to the high-reliability limit of Cor.~\ref{cor:hrlimit}. There is no conflict:
for every realization, the threshold is asymptotically determined by
$S_\Phi$, $T_\Phi(u)\sim(1-u)/S_\Phi$, and the spread of
$r_u(\Phi)=T_\Phi(u)/B_\Phi$ stems from the median normalization
$B_\Phi=\kappa_\Phi/S_\Phi$. Normalized by $1/S_\Phi$ instead, the thresholds
$S_\Phi T_\Phi(u)$ lie in $[\log(1/u),1/\imh u]$, whose relative width
$\rho(u)$ tends to one, so the normalized curves agree to first order as
$u\to1$ but still differ at every $u<1$. The persistence of the spread as
$u\to1$ is thus a consequence of the median normalization, whereas the
absence of common shape does not depend on the normalization.
\end{remark}

The MD bounds \eqref{eq:md_sandwich} depend on the geometry only through the
law of $S_\Phi$, which is explicit for the Poisson cellular model and yields
closed-form MD bounds.
\begin{lemma}
\label{lem:misr}
For the Poisson cellular model with $\delta<1$,
\begin{equation}
  \mathbb E\bigl[e^{-sS_\Phi}\bigr]
  =\frac{1}{{}_1F_1(-\delta;1-\delta;-s)},\qquad s\geq0,
  \label{eq:misr_lt}
\end{equation}
and
\begin{equation}
  \mathbb P(S_\Phi<\varepsilon)=\sinc\delta\,
  \varepsilon^{\delta},\qquad 0\leq\varepsilon\leq1 ,
  \label{eq:misr_cdf}
\end{equation}
where $\sinc x\triangleq\sin(\pi x)/(\pi x)$.
\end{lemma}

\begin{IEEEproof}
Conditioned on $r_0$, the interferers form a PPP of intensity $\lambda$ outside
the disk of radius $r_0$. For $f\colon[0,1]\to[0,1]$, the pgfl and the
substitution $y=(r_0/r)^\alpha$ give
$\mathbb E\bigl[\prod_if(x_i)\mid r_0\bigr]
=\exp\bigl(-\lambda\pi r_0^2\,\delta\int_0^1(1-f(y))y^{-\delta-1}dy\bigr)$.
Since $\lambda\pi r_0^2$ is unit-mean exponential,
$\mathbb E\bigl[\prod_if(x_i)\bigr]
=\bigl(1+\delta\int_0^1(1-f(y))y^{-\delta-1}dy\bigr)^{-1}$. For $f(y)=e^{-sy}$,
termwise integration gives
$\delta\int_0^1(1-e^{-sy})y^{-\delta-1}dy
=\sum_{k\geq1}\frac{\delta(-1)^{k+1}s^k}{k!\,(k-\delta)}
={}_1F_1(-\delta;1-\delta;-s)-1$, since
$(-\delta)_k/(1-\delta)_k=-\delta/(k-\delta)$. This proves
\eqref{eq:misr_lt}.

For \eqref{eq:misr_cdf}, with $\Gamma_k$ as in the proof of
Thm.~\ref{prop:nondegenerate}, the ratios $\Gamma_k/\Gamma_{k+1}$, $k\geq0$,
are independent,  and
$\Gamma_0/\Gamma_1$ is uniform on $[0,1]$. Hence
$x_1=(\Gamma_0/\Gamma_1)^{1/\delta}$ is independent of
$Y\triangleq S_\Phi/x_1=\sum_{i\geq1}(\Gamma_1/\Gamma_i)^{1/\delta}\geq1$, and
for $\varepsilon\leq1$,
$\mathbb P(S_\Phi<\varepsilon)
=\mathbb P\bigl(\Gamma_0/\Gamma_1<(\varepsilon/Y)^\delta\bigr)
=C\varepsilon^\delta$ with $C=\mathbb E[Y^{-\delta}]$, because
$(\varepsilon/Y)^\delta\leq1$. To identify $C$, note that
$\mathbb E[e^{-sS_\Phi}]=\int_0^\infty se^{-s\varepsilon}
\mathbb P(S_\Phi<\varepsilon)\,d\varepsilon
=C\,\Gamma(1+\delta)\,s^{-\delta}\bigl(1+o(1)\bigr)$ as $s\to\infty$, since the
contribution of $\varepsilon>1$ is at most $e^{-s}$. On the other hand,
${}_1F_1(-\delta;1-\delta;-s)=e^{-s}{}_1F_1(1;1-\delta;s)
\sim\Gamma(1-\delta)\,s^{\delta}$ as $s\to\infty$, by Kummer's transformation
and \cite[Sec.~13.7]{DLMF}, so by \eqref{eq:misr_lt}
$\mathbb E[e^{-sS_\Phi}]\sim s^{-\delta}/\Gamma(1-\delta)$. Comparing gives
$C=1/(\Gamma(1+\delta)\Gamma(1-\delta))=\sin(\pi\delta)/(\pi\delta)=\sinc\delta$.
\end{IEEEproof}

Differentiating \eqref{eq:misr_lt} at $s=0$ gives
$\mathbb E[S_\Phi]=\imh\delta=2/(\alpha-2)$, the known MISR
\cite{Haenggi2014MISR}. Combining Thm.~\ref{prop:sandwich} with
\eqref{eq:misr_cdf} yields closed-form MD bounds in the region where the
stringency $\sigma\triangleq\theta\imh u$ \cite{Haenggi2026QCells} is at least
one.

\begin{corollary}
\label{cor:closed_form}
For the Poisson cellular model with Rayleigh fading, if
$\theta\imh u\geq1$, then
\begin{equation}
  \sinc\delta\,\Bigl(\frac{\log(1/u)}{\theta}\Bigr)^{\!\delta}
  \;\leq\;\Fbar(\theta,u)\;\leq\;
  \sinc\delta\,\bigl(\theta\imh u\bigr)^{-\delta}.
  \label{eq:closed_form}
\end{equation}
\end{corollary}

\begin{figure}[t]
\centering
\includegraphics{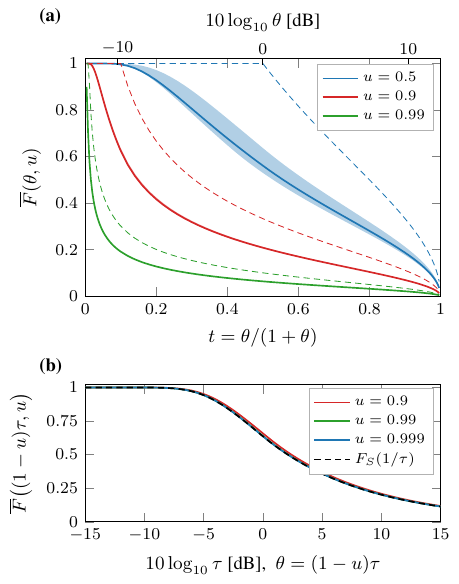}
\caption{Common-shape bounds for the Poisson cellular model with Rayleigh
fading and $\alpha=4$.
(a)~Exact MD (solid), bounds of Thm.~\ref{prop:sandwich} (shaded band),
and nearest-interferer bound $\min\{1,\sigma^{-\delta}\}$ (dashed), for
$u=0.5$, $0.9$, and $0.99$ on the MH scale $t=\mh\theta$. (b)~High-reliability collapse: exact
$\Fbar((1-u)\tau,u)$ for $u=0.9$, $0.99$, $0.999$ and the limit
$F_S(1/\tau)$ of Cor.~\ref{cor:hrlimit}. The exact MD and the law of $S_\Phi$ are
obtained by numerical Laplace inversion of $M_s(\theta)$ and
$\mathbb E[e^{-sS_\Phi}]$, respectively.}
\label{fig:sandwich}
\end{figure}

\begin{IEEEproof}
Both arguments of $\mathbb P(S_\Phi<\cdot)$ in \eqref{eq:md_sandwich} are at
most one, since $\log(1/u)\leq1/\imh u$, so \eqref{eq:misr_cdf} applies.
\end{IEEEproof}
The upper bound in \eqref{eq:closed_form}, $\sigma^{-\delta}\sinc\delta$,
improves upon the nearest-interferer bound $\Fbar(\theta,u)\leq\sigma^{-\delta}$
of \cite{Haenggi2026QCells} by the factor $\sinc\delta$, e.g., $0.64$ for
$\alpha=4$ and $0.41$ for $\alpha=3$, since $S_\Phi\geq x_1$ retains the mean
of the entire interference. The approximation in
\cite{QinKishkAlouini2023}, which keeps the nearest interferer exact and
replaces the others by their conditional mean, is neither an upper nor a lower
bound. The ratio of the two bounds in \eqref{eq:closed_form} is 
$\rho(u)^\delta$, about $1.03$ at $u=0.9$ for $\alpha=4$. Since the MD is
exactly separable in this region, $\Fbar(\theta,u)=g(u)\theta^{-\delta}$ for
$\sigma\geq1$ \cite{Haenggi2026QCells}, \eqref{eq:closed_form} brackets the separability
factor as
\begin{equation}
  \sinc\delta\,\bigl(\log(1/u)\bigr)^\delta\;\leq\;g(u)\;\leq\;
  \sinc\delta\,\bigl(\imh u\bigr)^{-\delta}.
  \label{eq:g_bounds}
\end{equation}
Fig.~\ref{fig:sandwich}(a) shows the bounds together with the exact MD and
the nearest-interferer bound for $\alpha=4$. 
The gap between the bounds is clearly visible only at $u=0.5$, where its maximum is $0.12$, and decreases to $0.017$ at $u=0.9$ and $0.0016$ at $u=0.99$.
The exact MD lies closer to the
lower bound, i.e., to the model with unfaded interference.
Fig.~\ref{fig:sandwich}(b) shows
the convergence of the MD to the limit $F_S(1/\tau)$ of Cor.~\ref{cor:hrlimit} under the rescaling $\tau=\theta/(1-u)$. The curves for $u=0.99$ and $0.999$ are visually indistinguishable from the limit.

\section{Relation to Earlier Structural Results}
\label{sec:connections}
Table~\ref{tab:connections} summarizes how four earlier results appear in the
present framework.

\emph{Duality.} The identity $\Fbar(\theta,u)=\PP(T_\Phi(u)>\theta)$ of
\cite{KalamkarHaenggi2019Duality}, i.e., \eqref{eq:duality}, identifies each
horizontal slice of the MD with the law of the threshold process at a fixed
reliability, which is the basis of horizontal transport.

\emph{Stringency.} By \eqref{eq:rankone}, a rank-one MD depends on
$(\theta,u)$ only through the transport coordinate $\theta/r_u$, which
combines the SIR threshold and the reliability into a single variable. For
the Hill shape, $r_u=1/\imh u$, and $\theta/r_u=\sigma$ is the stringency of
\cite[Lemma~4]{Haenggi2026QCells}. The nearest-interferer models of
\cite{Haenggi2026QCells} are of the type in Table~\ref{tab:cs_models} and
thus have common shape, whereas 
the representation \eqref{eq:rankone} is equivalent only to rank one.

\emph{Separability.} For $\sigma\geq1$, the Poisson MD is
$\Fbar(\theta,u)=g(u)\theta^{-\delta}$
\cite{FengHaenggi2020Separability,Haenggi2026QCells}, which is the rank-one
form $F_0(\theta/r_u)$ with $F_0(x)=g(1/2)x^{-\delta}$ and
$r_u=(g(u)/g(1/2))^{1/\delta}$. In this region, the MD is thus exactly
transport rank one, although the model does not have common shape
(Thm.~\ref{prop:nondegenerate}), a natural instance of
Remark~\ref{rem:rankone}; $g(u)$ is bracketed by \eqref{eq:g_bounds}.

\emph{Shift.} For a broad class of stationary cellular deployments, the
ASAPPP (``approximate SIR analysis based on the PPP'') approach
\cite{GantiHaenggi2016} shifts the SIR distribution of the PPP by the gain
$G_0=\mathrm{MISR}_{\rm PPP}/\mathrm{MISR}$, and AMAPPP
\cite{KalamkarHaenggi2019Shift} extends the shift to the MD,
\begin{equation}
  \Fbar_\Phi(\theta,u)\approx\Fbar_{\mathrm{PPP}}\Bigl(\frac{\theta}{G_0},u\Bigr).
  \label{eq:amappp}
\end{equation}
Since $\mathrm{MISR}=\mathbb E[S_\Phi]$, the gain $G_0$ compares only the means
of $S_\Phi$, which suffices for the asymptotic shift of the SIR distribution,
whereas the high-reliability MD is governed by its entire law
(Cor.~\ref{cor:hrlimit}). Hence \eqref{eq:amappp} reproduces the high-reliability limit
of Cor.~\ref{cor:hrlimit} for all $\tau>0$ if and only if $S_\Phi\overset{d}{=}S_{\rm PPP}/G_0$.
AMAPPP and
transport rank one are complementary translations on the log-threshold axis:
AMAPPP shifts all horizontal slices by the same $\log G_0$ between
deployments, whereas transport rank one shifts the slice at $u$ by
$\log r_{u|u_0}$ within one deployment.

\begin{table}[t]
\centering
\caption{Earlier structural results in the transport framework.}
\label{tab:connections}
\setlength{\tabcolsep}{3pt}\footnotesize
\renewcommand{\arraystretch}{1.2}
\begin{tabular}{@{}lll@{}}
\toprule
Result & Form & Interpretation here\\
\midrule
Duality \cite{KalamkarHaenggi2019Duality} & $\mathbb P(T_\Phi(u)>\theta)$
  & horizontal slices are threshold laws\\
Stringency \cite{Haenggi2026QCells} & $\theta\imh u$
  & transport coordinate $\theta/r_u$ (Hill)\\
Separability \cite{FengHaenggi2020Separability} & $g(u)\theta^{-\delta}$
  & exactly transport rank one\\
 Shift \cite{GantiHaenggi2016,KalamkarHaenggi2019Shift} & $\theta/G_0$
  & $G_0$ ratio of means of $S_\Phi$\\
\bottomrule
\end{tabular}
\end{table}

\section{A Single-Reference-Slice Method}
\label{sec:recipe}
Prop.~\ref{prop:transport} and the tractability of the vertical
direction (Section~\ref{sec:tractable}) suggest a practical method for approximating 
MDs that are close to rank one. It is summarized in
Algorithm~\ref{alg:recipe}. The moments $M_b(\theta)$ are the only model-specific inputs,
and the complete MD is approximated by transporting a single reconstructed vertical slice.
The shape $\Psi$ is taken from a low-parameter family $\{\Psi_\nu\}$ of continuous,
strictly decreasing ccdfs with $\Psi_\nu(1)=1/2$, such as $\Psi_n$ in
\eqref{eq:Psi_n}, and $W^{(\nu)}_c$ denotes the corresponding reliability warp
\eqref{eq:warp}. For a reconstructed reference slice and a candidate shape
$\Psi_\nu$, the moments implied by transport are
\begin{equation}
  \widehat M^{(\nu)}_b(\theta)\triangleq b\int_0^1u^{b-1}
  \widehat\Fbar\bigl(\theta_0,W^{(\nu)}_{\theta_0/\theta}(u)\bigr)\,du,
  \label{eq:Mb_transport}
\end{equation}
which is the right side of the moment consistency
\eqref{eq:moment_consistency} written in terms of the slice.

\begin{algorithm}[t]
\caption{Single-reference-slice MD approximation by vertical transport}
\label{alg:recipe}
\begin{algorithmic}[1]
\Require moments $M_b(\theta)$, e.g., from the pgfl; reference threshold
  $\theta_0$; number of moments $N$; shape family $\{\Psi_\nu\}$; disjoint
  calibration and validation threshold sets $\Theta_{\mathrm{cal}}$ and
  $\Theta_{\mathrm{val}}$, not containing $\theta_0$
\Ensure approximation $\widehat\Fbar(\theta,u)$ for all $\theta>0$, $u\in(0,1)$
\State Compute $M_b(\theta_0)$, $b=1,\dots,N$.
\State Reconstruct the reference slice $\widehat\Fbar(\theta_0,\cdot)$ from
  $\{M_b(\theta_0)\}_{b=1}^N$ by a Hausdorff moment method.
\State Calibrate the shape by moment consistency:
  \[
    \hat\nu=\arg\min_\nu\sum_{\theta\in\Theta_{\mathrm{cal}}}\sum_{b}
    w_b\bigl(M_b(\theta)-\widehat M^{(\nu)}_b(\theta)\bigr)^2,
  \]
  and set $\Psi=\Psi_{\hat\nu}$.
\State Transport the reference slice:
  $\widehat\Fbar(\theta,u)=\widehat\Fbar\bigl(\theta_0,W_{\theta_0/\theta}(u)\bigr)$.
\State Validate: compare $\widehat M^{(\hat\nu)}_b(\theta)$ with
  $M_b(\theta)$ for $\theta\in\Theta_{\mathrm{val}}$.
\end{algorithmic}
\end{algorithm}

\emph{Practical choices.} Under a rank-one MD, any exact reference slice yields the same
surface. With a reconstructed slice, transport far from $\theta_0$ evaluates
$\widehat\Fbar(\theta_0,\cdot)$ near $0$ or $1$, where Hausdorff
reconstructions are least accurate, 
so $\theta_0$ should lie at the center of the threshold
range of interest on the logarithmic scale; for a wide range, several
reference slices can be used, each $\theta$ being transported from the nearest
one.
For the Poisson cellular model with Rayleigh fading, the moments in Step~1 are
\cite{Haenggi2016Meta} 
\begin{equation}
  M_b(\theta)=\frac{1}{{}_2F_1(b,-\delta;1-\delta;-\theta)},
  \qquad \delta=\frac{2}{\alpha},
  \label{eq:Mb_ppp}
\end{equation}
and the methods in \cite{WangHaenggi2024Hausdorff,WangHaenggi2024Sensitivity}
can be used for Step~2. Weights $w_b$ that favor $b\geq2$ emphasize high
reliabilities. Alternatively, $\Psi$ can be taken from a physical model, such
as $\Psi_n$ with $n$ chosen from a typical value of $\kappa_\Phi$, or
identified by Mellin inversion (Remark~\ref{rem:mellin}). Since Steps~3 and~5 both use
moment consistency, the validation thresholds must differ from the
calibration thresholds. For non-Poisson deployments with AMAPPP gain $G_0$,
Step~4 becomes $\widehat\Fbar_\Phi(\theta,u)=\widehat\Fbar_{\mathrm{PPP}}
\bigl(\theta_0,W_{\theta_0G_0/\theta}(u)\bigr)$.

\emph{Comparison with standard methods.} Gil--Pelaez inversion, the beta
approximation, and Hausdorff inversion are repeated at every threshold: for
$K$ target thresholds, per-threshold Hausdorff inversion requires $K$
reconstructions from $N$ moments each. The proposed method requires one
reconstruction plus a few moments at the calibration and validation
thresholds, and its error arises from the reconstruction of the reference
slice, the departure of the MD from rank one, and the restriction of the
shape family. It does not replace Hausdorff inversion but
uses only one reconstruction. 
For example, for $K=69$ thresholds ($0.5$-dB steps over $[-12,22]$~dB) and
$N=12$, per-threshold inversion requires $828$ moments and $69$
reconstructions, whereas Algorithm~\ref{alg:recipe} with the calibration and
validation sets of Section~\ref{sec:results} requires $12+6\cdot4=36$ moments
and one reconstruction.
Its advantage is largest when moments
are expensive and the MD is needed on a dense threshold grid; for one or two
thresholds, the beta approximation may remain simplest.

\section{Numerical Results for Rayleigh Fading}
\label{sec:results}

We evaluate the Poisson cellular model with Rayleigh fading for
$\alpha\in\{3,4,6\}$. Since $\mathbb E[e^{-sX}]=M_s(\theta)$ for
$X=-\log P_{\mathrm s}(\theta;\Phi)$, the exact MD
$\Fbar(\theta,u)=\mathbb P(X<\log(1/u))$ is a Laplace inversion of the
complex moments, equivalent to Gil--Pelaez inversion
\cite{GilPelaez1951} with the integration contour shifted into the right
half-plane. We invert numerically with the Euler algorithm
\cite{AbateWhitt1995}, evaluating $M_s(\theta)$ by its integral representation;
the result reproduces the integer moments \eqref{eq:Mb_ppp} for
$b\leq4$ and $10\log_{10}\theta\in[-10,20]$ to within an absolute error of
$2\times10^{-6}$ and a relative error of $10^{-4}$.
Statistics of individual
realizations are obtained by Monte Carlo simulation of $2\times10^4$
realizations per value of $\alpha$, using the first $2000$ points ($5000$ for
$\alpha=3$) of the Poisson process $\{\Gamma_k\}$ and the mean of the
remaining interference. The simulated MD agrees with the exact MD to within
$0.005$, consistent with the Monte Carlo standard deviation. The results are
summarized in Table~\ref{tab:results}.

\begin{table}[t]
\centering
\caption{Scale, shape, rank-one defect, and threshold errors for the Poisson
cellular model with Rayleigh fading. Rows marked FJ use a Fourier--Jacobi (FJ) expansion
with $N=12$ moments.}
\label{tab:results}
\setlength{\tabcolsep}{3pt}\footnotesize
\begin{tabular}{@{}lccc@{}}
\toprule
 & $\alpha=3$ & $\alpha=4$ & $\alpha=6$\\
\midrule
\multicolumn{4}{@{}l}{\emph{Scale and shape}}\\
$\kappa_\Phi$: 5\% quantile & 0.700 & 0.711 & 0.729\\
$\kappa_\Phi$: median & 0.716 & 0.746 & 0.796\\
$\kappa_\Phi$: 95\% quantile & 0.800 & 0.895 & 0.978\\
std.\ of $10\log_{10}B_\Phi$ [dB] & 7.06 & 9.02 & 13.30\\
std.\ of $10\log_{10}r_{0.9}(\Phi)$ [dB] & 0.17 & 0.26 & 0.33\\
std.\ of $10\log_{10}r_{0.99}(\Phi)$ [dB] & 0.20 & 0.30 & 0.39\\
Spearman corr.\ of $B_\Phi$, $\kappa_\Phi$ & 0.47 & 0.37 & 0.24\\
\midrule
\multicolumn{4}{@{}l}{\emph{Calibrated shape}}\\
$\kappa(\hat n)$ ($\hat n$) & 0.724 (8.1) & 0.754 (4.2) & 0.800 (2.5)\\
\midrule
\multicolumn{4}{@{}l}{\emph{Rank-one defect $\varepsilon^*$ [dB]}}\\
$u\in[0.5,0.9]$, all & 0.048 & 0.069 & 0.080\\
$u\in[0.9,0.99]$, all & 0.008 & 0.011 & 0.013\\
$u\in[0.5,0.9]$, window & 0.022 & 0.041 & 0.065\\
$u\in[0.9,0.99]$, window & $<$0.001 & $<$0.001 & $<$0.001\\
\midrule
\multicolumn{4}{@{}l}{\emph{Threshold error [dB], $u\in[0.5,0.9]$}}\\
Alg.~1, one slice & 1.00 & 0.84 & 0.55\\
Alg.~1, three slices & 0.06 & 0.18 & 0.39\\
Alg.~1, one FJ slice & 1.05 & 0.83 & 1.32\\
Alg.~1, three FJ slices & 0.07 & 0.17 & 0.36\\
Per-threshold FJ & 0.02 & 0.06 & 0.09\\
Beta approximation & 0.58 & 0.81 & 0.93\\
\midrule
\multicolumn{4}{@{}l}{\emph{Threshold error [dB], $u\in[0.9,0.99]$}}\\
Alg.~1, one slice & 0.10 & 0.10 & 0.10\\
Alg.~1, three slices & 0.02 & 0.04 & 0.04\\
Alg.~1, one FJ slice & 0.10 & 0.19 & 3.94\\
Alg.~1, three FJ slices & 0.37 & 0.30 & 0.63\\
Per-threshold FJ & 0.16 & 0.29 & 0.51\\
Beta approximation & 2.17 & 3.89 & 4.74\\
\bottomrule
\end{tabular}
\end{table}

\subsection{Scale and Shape}
\begin{figure}[t]
  \centering
  \includegraphics{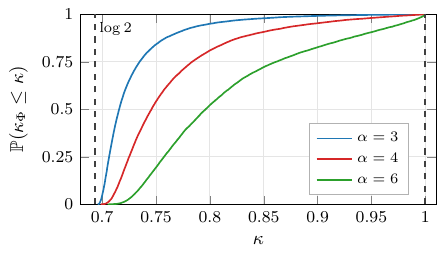}
  \caption{Distribution of the normalized slope $\kappa_\Phi=B_\Phi S_\Phi$
  for the Poisson cellular model with Rayleigh fading
  ($2\times10^4$ realizations per value of $\alpha$). The dashed lines mark
  the bounds $\log2$ and $1$ of \eqref{eq:kappa_slope}, which by
  Thm.~\ref{prop:nondegenerate} cannot be improved.}
  \label{fig:kappa}
\end{figure}

Fig.~\ref{fig:kappa} shows the distribution of the normalized slope
$\kappa_\Phi$. It is concentrated near the lower end of $(\log2,1)$, with
medians $0.716$, $0.746$, and $0.796$ for $\alpha=3$, $4$, and $6$, respectively,
and has a thin upper tail that reaches
values close to $1$, in agreement with Thm.~\ref{prop:nondegenerate}. The
mass moves toward $1$ as $\alpha$ increases, since the nearest interferer then
dominates more often. For every realization, the margins $r_{0.9}(\Phi)$ and
$r_{0.99}(\Phi)$ lie within the bounds \eqref{eq:ru_lens} of Cor.~\ref{cor:shape}.

The scale varies far more than the shape. The standard deviation of
$10\log_{10}B_\Phi$ is $7$--$13$~dB, while that of the normalized margin
$10\log_{10}r_u(\Phi)$ is $0.17$--$0.39$~dB at $u=0.9$ and $u=0.99$. The variance
of the shape term $\log r_u(\Phi)$ is less than $0.12\%$ of the variance of
$\log T_\Phi(u)$ at these reliabilities, which quantifies the collapse in
Fig.~\ref{fig:intro}. Scale
and shape are not independent: the Spearman correlation of $B_\Phi$ and
$\kappa_\Phi$ is $0.24$--$0.47$, i.e., users with a high median SIR tend to
have more concentrated interference. 
This dependence does not affect Remark~\ref{rem:mellin}, which requires
only rank one. The small rank-one defect of $0.08$~dB suggests that the Mellin
quotient may provide a good approximation of the transport shape.

\subsection{Rank-One Defect of the MD}
To quantify the departure of the MD from rank one, we
define the rank-one defect over a reliability set $\mathcal U$ as
\begin{equation}
  \varepsilon^*(\mathcal U)\triangleq\min_{\{r_u\}}\max_{p}\,\frac12
  \Bigl[\max_{u\in\mathcal U}-\min_{u\in\mathcal U}\Bigr]
  10\log_{10}\frac{\theta_p(u)}{r_u}.
  \label{eq:defect}
\end{equation}
For fixed $\{r_u\}$, the optimal offset of each row of the matrix
$10\log_{10}(\theta_p(u)/r_u)$ is obtained by centering the row, so
$\varepsilon^*$ is the $L^\infty$ distance of the level-curve matrix
$10\log_{10}\theta_p(u)$ from the additive form \eqref{eq:additive}.
It is the
smallest maximum threshold error with which any rank-one MD can reproduce the
level curves, and hence a lower bound on the error of every transport
method based on a single slice, including Algorithm~\ref{alg:recipe} with an exact
reference slice and the best possible shape. The minimization is a linear
program in $\{10\log_{10}r_u\}$. 
We use $p\in\{0.05,0.10,\dots,0.95\}$,
$\mathcal U=\{0.5,0.6,0.7,0.8,0.85,0.9\}$ and
$\mathcal U=\{0.9,0.93,0.95,0.97,0.98,0.99\}$, and the exact level
curves, either entirely (``all'' in Table~\ref{tab:results}) or only their
points with $10\log_{10}\theta_p(u)\in[-10,20]$ (``window'').

\begin{figure}[t]
  \centering
  \includegraphics[width=0.9\columnwidth]{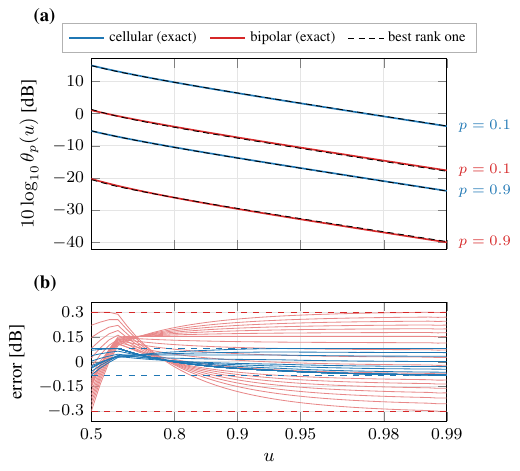}
  \caption{Exact level curves of the MD and their best rank-one approximation
for Rayleigh fading, $\alpha=4$, and $u\in[0.5,0.99]$, for the Poisson
cellular (blue) and bipolar (red, $\lambda\pi R^2=1$) models. (a)~Exact
$\theta_p(u)$ (solid) and $r_u x_p$ (dashed) for $p=0.1$ and $0.9$, with
$\{r_u\}$ from \eqref{eq:defect} for $\mathcal U=[0.5,0.99]$ and
$10\log_{10}x_p$ the optimal row offset.
(b)~Difference between exact and rank-one level curves in
dB for $p\in\{0.05,0.10,\dots,0.95\}$; the dashed lines mark the rank-one
defects, $\pm0.08$~dB (cellular) and $\pm0.30$~dB (bipolar).}
\label{fig:rankone}
\end{figure}

The defect is very small (Table~\ref{tab:results}): at most $0.08$~dB for
$u\in[0.5,0.9]$ and about $0.01$~dB for $u\in[0.9,0.99]$ over all level
curves with $p\in[0.05,0.95]$, about ten times below the bounds $0.80$~dB
and $0.12$~dB that Cor.~\ref{cor:r1bound} gives for any point process, and
below $0.001$~dB for $u\in[0.9,0.99]$ in the threshold window $[-10,20]$~dB.

Fig.~\ref{fig:rankone} shows that the exact
level curves of the Poisson cellular model are almost exact translates of one
another in dB. There are two structural reasons. First, the MD is
exactly rank one in the separable region $\sigma\geq1$
(Section~\ref{sec:connections}), and in the window $\sigma\geq0.9$ for
$u\geq0.9$. Second, as $u\to1$, the MD approaches the rank-one form
$F_S\bigl((1-u)/\theta\bigr)$ by Cor.~\ref{cor:hrlimit}, so the defect
outside the separable region also decreases with $u$. In comparison, the width of
the $5$--$95\%$ quantile interval of the
conditional margins $10\log_{10}r_u(\Phi)$ ranges from $0.48$ to $1.09$~dB at $u=0.9$ and
from $0.57$ to $1.26$~dB at $u=0.99$. The MD is thus much closer to rank one than the
conditional curves are to common shape, as anticipated in
Remark~\ref{rem:curve_vs_md}.

\subsection{Accuracy of Algorithm~\ref{alg:recipe}}
We apply Algorithm~\ref{alg:recipe} with $\theta_0=1$, the family $\Psi_n$ in
\eqref{eq:Psi_n}, calibration thresholds
$\Theta_{\mathrm{cal}}=\{-6,6\}$~dB, moments $b=1,\dots,4$, and relative
weights $w_b=M_b(\theta)^{-2}$. To separate the transport error from the
reconstruction error, which is studied
in~\cite{WangHaenggi2024Hausdorff,WangHaenggi2024Sensitivity}, the reference
slice in Step~2 is the exact slice. The calibrated parameters $\hat n=8.1$, $4.2$, and
$2.5$ are close to the values implied by $\kappa_\Phi$
(Table~\ref{tab:results}). On the validation thresholds
$\Theta_{\mathrm{val}}=\{-9,9,15,20\}$~dB, the transported moments match the
exact moments to within $2.9\%$, $2.2\%$, and $1.2\%$.

\begin{figure}[t]
  \centering
  \includegraphics{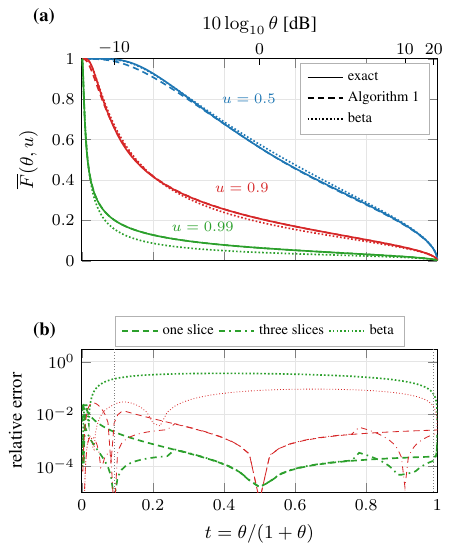}
  \caption{Algorithm~\ref{alg:recipe} for the Poisson cellular model with
  Rayleigh fading and $\alpha=4$, with $\Psi_n$ calibrated by moment consistency ($\hat n=4.2$).
  (a) Exact MD (solid), Algorithm~\ref{alg:recipe} (dashed)
  with one exact reference slice at $\theta_0=1$, and beta
  approximation (dotted) for $u=0.5$, $0.9$, and $0.99$. (b) Relative error
  $|\hat{\Fbar}-\Fbar|/\Fbar$ for $u=0.99$ (thick) and $u=0.9$ (thin), for
  one reference slice, three reference slices ($-10$, $0$, $10$~dB), and the
  beta approximation. The dotted vertical lines mark the window
  $[-10,20]$~dB.}
  \label{fig:alg1}
\end{figure}

We measure accuracy by the threshold error
$10\log_{10}(\hat\theta_p(u)/\theta_p(u))$, the SIR margin error at a given
user percentile and reliability, and report its maximum magnitude over
$p\in\{0.05,\dots,0.95\}$ and the window; at high reliability, 
$\Fbar$ varies slowly with the threshold, so small
absolute errors in $\Fbar$ can correspond to errors of several dBs in
the threshold.
Fig.~\ref{fig:alg1} and Table~\ref{tab:results} compare the result with the
exact MD and with the beta approximation, which is applied separately at each
threshold with exact first and second moments. At high reliability,
$u\in[0.9,0.99]$,
Algorithm~\ref{alg:recipe} is accurate to $0.1$~dB in threshold for all
$\alpha$, and the relative MD error $|\hat{\Fbar}-\Fbar|/\Fbar$ at $u=0.99$ is
about $0.2\%$ for $\alpha=4$. The beta approximation, which matches only two
moments, misses the tail of the slices and is off by $2$--$5$~dB, with relative
MD errors up to $36\%$.
For $u\in[0.5,0.9]$, the two methods are comparable, with errors
of $0.5$--$1$~dB.

Since $\varepsilon^*\leq0.065$~dB in the same window, these errors are not
primarily due to a departure from rank one. They stem mainly from two choices
in the method: the one-parameter family $\Psi_n$, whose quantiles $r_u$ cannot
match the optimal ones over the whole range of $u$, and the reference slice,
which fixes each level curve at its crossing with $\theta_0$. Using several
reference slices reduces both: with three reference slices at $-10$, $0$, and
$10$~dB, each calibrated at $\pm3$~dB and used for the thresholds nearest to
it, the errors drop to $0.06$--$0.39$~dB for $u\in[0.5,0.9]$ and
$0.02$--$0.04$~dB for $u\in[0.9,0.99]$. Since the method requires only $r_u$,
not a particular shape family, a more flexible estimate of $r_u$ could reduce
the error further.

\emph{Moment-based reference slice.} Finally, we run Algorithm~\ref{alg:recipe}
with the reference slice in Step~2 reconstructed from $N=12$ moments
by a Fourier--Jacobi (FJ)
expansion around the beta approximation \cite{GuruacharyaHossain2018}, which matches the first $N$
moments, and compare it with the same reconstruction applied separately at
every threshold (rows marked FJ in Table~\ref{tab:results}). The FJ
reconstruction of the slice at $\theta_0=0$~dB has maximum errors of $0.002$,
$0.005$, and $0.018$ for $\alpha=3$, $4$, and $6$, concentrated near $u=1$,
where the slice has a power-law singularity. Since transport to larger
thresholds draws on this part of the slice, the high-reliability error grows
from $0.1$~dB with the exact slice to $0.1$--$0.2$~dB for $\alpha=3,4$ and to
$3.9$~dB for $\alpha=6$ with one slice. With three reference slices, it is
$0.3$--$0.6$~dB, which is larger for $\alpha=3,4$ but much smaller for
$\alpha=6$.
Per-threshold FJ with the same $N$ achieves $0.02$--$0.09$~dB for
$u\in[0.5,0.9]$ and $0.2$--$0.5$~dB for $u\in[0.9,0.99]$, which at high
reliability is better than three slices but not than one slice for
$\alpha=3,4$; it requires one reconstruction per threshold, $69$ here,
instead of one or three.
Except for the single slice at $\alpha=6$, all FJ-based variants remain far more accurate than the beta
approximation at high reliability. With the FJ slice, the validation moments
in Step~5 deviate by $11$--$12\%$, compared with at most $3\%$ with the exact
slice, so the validation step indicates the reduced accuracy. The end-to-end
accuracy is thus limited by the reconstruction of the reference slice near
$u=1$, which favors Hausdorff methods with improved tail handling
\cite{WangHaenggi2024Hausdorff,WangHaenggi2024Sensitivity}; for the Poisson
model, the closed-form tail of Cor.~\ref{cor:closed_form} could also be
imposed.

\section{Nakagami Fading and Other Extensions}
\label{sec:ppp}\label{sec:nakagami}\label{sec:extensions}
{\em Nakagami fading.}
For Nakagami-$m$ desired-link fading with $m>1$, the common-shape bounds of
Section~\ref{sec:poissrayl} do not extend directly.
The high-reliability limit, however, still holds. Since the cdf of the desired
fading satisfies $F_h(x)\leq c_mx^m$ with $c_m=m^m/\Gamma(m+1)$ and
$F_h(x)\sim c_mx^m$ as $x\to0$, dominated convergence gives
$1-P_{\mathrm s}(\theta;\varphi)\sim c_m\theta^m S_\varphi^{(m)}$ as $\theta\to 0$, where
$S_\varphi^{(m)}\triangleq\mathbb E[I_\varphi^m]$, $I_\varphi=\sum_ih_ix_i$,
is the $m$th moment of the interference over the interferer fading, which is
finite if $\mathbb E[h^m]<\infty$ (e.g., for Nakagami interferer fading),
by Minkowski's inequality. Hence
\begin{equation}
  T_\Phi(u)\sim\Bigl(\frac{1-u}{c_m S_\Phi^{(m)}}\Bigr)^{1/m},
  \qquad u\to1,
  \label{eq:hr_nakagami}
\end{equation}
so that $10\log_{10}T_\Phi(u)=\frac{10}{m}\log_{10}(1-u)+O(1)$ a.s.\ as
$u\to1$, and the high-reliability limit is governed by the law of
$S_\Phi^{(m)}$, a generalization of the conditional
MISR \cite{GantiHaenggi2016}, in place of $S_\Phi$. For $m>1$,
$S_\varphi^{(m)}$ depends on the interferer fading, so,
unlike in the Rayleigh case, interferer fading matters at high reliability.

A natural generalization of $\Psi_n$ to all reliabilities follows from
approximating the aggregate interference by a gamma random variable with
shape $\nu$, independent of the desired-link fading. The SIR is then scaled
beta-prime with parameters $(m,\nu)$, and median normalization gives the
shape family
\begin{equation}
  \Psi_{\mathrm{BP}}(r;m,\nu)
  =1-I_{\mh{(q_{m,\nu}r)}}(m,\nu),
  \label{eq:BPshape}
\end{equation}
where $q_{m,\nu}$ is the median of a beta-prime $(m,\nu)$ random variable.
For $\nu=nm$, this is the shape of $n$ equidistant interferers
(Table~\ref{tab:cs_models}), so the effective number of interferers is
$n_{\rm eff}=\nu/m$. The cases $\nu=m$ and $\nu\to\infty$ give the
single-interferer model and the model with unfaded interference, and $m=1$
gives $\Psi_n$ with $n=\nu$.

\emph{Other extensions.} In the Poisson bipolar network with link distances $R$,
interferers may be closer than the desired transmitter, so $x_i$ is unbounded, but
Thm.~\ref{prop:sandwich} and Cors.~\ref{cor:hrlimit}
and~\ref{cor:shape} still hold, with a one-sided $\delta$-stable $S_\Phi$. If
ALOHA with transmit probability $p$ is averaged in the conditional success
probability \cite{Haenggi2016Meta}, a single interferer can reduce
$P_{\mathrm s}$ only to $1-p$, and the shape bounds no longer hold. 
Algorithm~\ref{alg:recipe}, however, does not rely on these bounds. 
For the Poisson bipolar network with $\alpha=4$ and all transmitters active, 
the rank-one defect is $0.30$~dB on $u\in[0.5,0.99]$ (see Fig.~\ref{fig:rankone}),
larger than in the cellular case but still small. The defect is invariant to the choice
of $\lambda R^2$.
For non-Poisson deployments, the AMAPPP gain can be applied before transport,
with repulsive and clustered models \cite{SahaAfshangDhillon2020} as natural
test cases. When the MD is not close to rank one, the shape can be allowed to
vary through $\kappa_\Phi$: with $\Psi_\kappa\triangleq\Psi_{n(\kappa)}$, the
MD is approximated by $\mathbb P\bigl(B_\Phi\Psi_{\kappa_\Phi}^{-1}(u)>\theta
\bigr)$, which is determined by the joint law of $(B_\Phi,\kappa_\Phi)$.

\section{Conclusions}
\label{sec:conclusion}
This paper develops a scale--shape view of the SIR meta distribution.
Normalizing the SIR by its conditional median gives the exact factorization
$\mathrm{SIR}=B_\Phi R_\Phi$ into a geometry-dependent SIR scale and an
effective fading normalized to median one. Slice transport requires only
transport rank one, which is weaker than common shape and can be tested
through the additivity of the level curves in dB; since fixed-threshold slices
have the standard MD moments, it leads to the single-reference-slice method.
This also explains why low-dimensional descriptions of MDs, such as the meta
statistics of \cite{HadaviHaenggi2026MetaStats}, exist: the dominant degree of
freedom is the random scale $B_\Phi$.

For Rayleigh fading and any point process, the MD is bracketed by two
common-shape models determined by the conditional MISR $S_\Phi$, every
normalized success curve lies between $2^{-r}$ and $1/(1+r)$, and at high
reliability the MD converges to a limit given by the law of $S_\Phi$. The
Poisson cellular model does not have common shape
(Thm.~\ref{prop:nondegenerate}), yet its MD is within $0.08$~dB of transport
rank one.

\emph{Implications for network design.} The factorization
$T_\Phi(u)\approx B_\Phi r_u$ is a link budget for interference-limited
networks: in dB, the threshold that a link supports at reliability $u$ is its
geometry-dependent median SIR minus a reliability margin $-10\log_{10}r_u$
that is nearly the same for all links. For Rayleigh fading and any point
process, raising the reliability from $50\%$ to $90\%$ costs between $8.2$ and
$9.5$~dB, and raising it to $99\%$ between $18.4$ and $20.0$~dB
(Cor.~\ref{cor:shape}). Hence the geometry mainly determines the median SIR of
each link and the fading determines the margin, so that the two can be
addressed by separate design levers. Deployment, association, power control,
coordination, and interference cancellation act primarily on the distribution
of $B_\Phi$; when the transport map is essentially unchanged, their threshold
gain at a given percentile is nearly independent of the reliability level
(Cor.~\ref{cor:gains}). As $u\to1$, the threshold decreases by $10$~dB for
every tenfold reduction of $1-u$ under Rayleigh fading (Cor.~\ref{cor:hrlimit}), and by about
$10/m$~dB for desired-link diversity of order $m$, which changes the slope of
the margin rather than its offset. Cancelling a dominant interferer can help
twice: it raises $B_\Phi$, and if the remaining interference is less
concentrated, it also reduces the high-reliability margin, by up to $1.6$~dB
(Cor.~\ref{cor:shape}). Finally, as path loss and fading do at the link level,
the two factors provide a two-stage abstraction for system-level evaluation:
deployments and transmission schemes can be compared through the distribution
of the scale together with a single margin curve.

\balance
\bibliographystyle{IEEEtran}
\bibliography{slice_transport_refs_updated}

\begin{thebibliography}{10}
\providecommand{\url}[1]{#1}
\csname url@samestyle\endcsname
\providecommand{\newblock}{\relax}
\providecommand{\bibinfo}[2]{#2}
\providecommand{\BIBentrySTDinterwordspacing}{\spaceskip=0pt\relax}
\providecommand{\BIBentryALTinterwordstretchfactor}{4}
\providecommand{\BIBentryALTinterwordspacing}{\spaceskip=\fontdimen2\font plus
\BIBentryALTinterwordstretchfactor\fontdimen3\font minus
  \fontdimen4\font\relax}
\providecommand{\BIBforeignlanguage}[2]{{%
\expandafter\ifx\csname l@#1\endcsname\relax
\typeout{** WARNING: IEEEtran.bst: No hyphenation pattern has been}%
\typeout{** loaded for the language `#1'. Using the pattern for}%
\typeout{** the default language instead.}%
\else
\language=\csname l@#1\endcsname
\fi
#2}}
\providecommand{\BIBdecl}{\relax}
\BIBdecl

\bibitem{Haenggi2016Meta}
M.~Haenggi, ``The meta distribution of the {SIR} in {P}oisson bipolar and
  cellular networks,'' \emph{IEEE Transactions on Wireless Communications},
  vol.~15, no.~4, pp. 2577--2589, 2016.

\bibitem{GilPelaez1951}
J.~Gil-Pelaez, ``Note on the inversion theorem,'' \emph{Biometrika}, vol.~38,
  no. 3--4, pp. 481--482, 1951.

\bibitem{Haenggi2018Efficient}
M.~Haenggi, ``Efficient calculation of meta distributions and the performance
  of user percentiles,'' \emph{IEEE Wireless Communications Letters}, vol.~7,
  no.~6, pp. 982--985, 2018.

\bibitem{WangHaenggi2024Hausdorff}
X.~Wang and M.~Haenggi, ``Fast {H}ausdorff moment transforms for meta
  distributions in wireless networks,'' \emph{IEEE Transactions on Wireless
  Communications}, vol.~23, no.~4, pp. 2607--2621, 2024.

\bibitem{WangHaenggi2024Sensitivity}
------, ``The sensitivity of meta distributions to their moments,'' \emph{IEEE
  Transactions on Wireless Communications}, vol.~23, no.~12, pp.
  19\,003--19\,016, 2024.

\bibitem{GantiHaenggi2016}
R.~K. Ganti and M.~Haenggi, ``Asymptotics and approximation of the {SIR}
  distribution in general cellular networks,'' \emph{IEEE Transactions on
  Wireless Communications}, vol.~15, no.~3, pp. 2130--2143, 2016.

\bibitem{KalamkarHaenggi2019Shift}
S.~S. Kalamkar and M.~Haenggi, ``Simple approximations of the {SIR} meta
  distribution in general cellular networks,'' \emph{IEEE Transactions on
  Communications}, vol.~67, no.~6, pp. 4393--4406, 2019.

\bibitem{KalamkarHaenggi2019Duality}
------, ``Per-link reliability and rate control: Two facets of the {SIR} meta
  distribution,'' \emph{IEEE Wireless Communications Letters}, vol.~8, no.~4,
  pp. 1244--1247, 2019.

\bibitem{FengHaenggi2020Separability}
K.~Feng and M.~Haenggi, ``Separability, asymptotics, and applications of the
  {SIR} meta distribution in cellular networks,'' \emph{IEEE Transactions on
  Wireless Communications}, vol.~19, no.~7, pp. 4806--4816, 2020.

\bibitem{Haenggi2026QCells}
M.~Haenggi, ``{Q} cells in wireless networks,'' \emph{IEEE Transactions on
  Wireless Communications}, vol.~25, pp. 9719--9730, 2026.

\bibitem{SpringerThompson1966}
M.~D. Springer and W.~E. Thompson, ``The distribution of products of
  independent random variables,'' \emph{SIAM Journal on Applied Mathematics},
  vol.~14, no.~3, pp. 511--526, 1966.

\bibitem{Haenggi2014MISR}
M.~Haenggi, ``The mean interference-to-signal ratio and its key role in
  cellular and amorphous networks,'' \emph{IEEE Wireless Communications
  Letters}, vol.~3, no.~6, pp. 597--600, 2014.

\bibitem{DLMF}
F.~W.~J. Olver, A.~B. Olde~Daalhuis, D.~W. Lozier, B.~I. Schneider, R.~F.
  Boisvert, C.~W. Clark, B.~R. Miller, B.~V. Saunders, H.~S. Cohl, M.~A.
  McClain \emph{et~al.}, ``{NIST} digital library of mathematical functions,''
  \url{https://dlmf.nist.gov/}, ch.~13.

\bibitem{QinKishkAlouini2023}
Y.~Qin, M.~A. Kishk, and M.-S. Alouini, ``A dominant interferer plus mean
  field-based approximation for {SINR} meta distribution in wireless
  networks,'' \emph{IEEE Transactions on Communications}, vol.~71, no.~6, pp.
  3663--3678, 2023.

\bibitem{AbateWhitt1995}
J.~Abate and W.~Whitt, ``Numerical inversion of {L}aplace transforms of
  probability distributions,'' \emph{ORSA Journal on Computing}, vol.~7, no.~1,
  pp. 36--43, 1995.

\bibitem{GuruacharyaHossain2018}
S.~Guruacharya and E.~Hossain, ``Approximation of meta distribution and its
  moments for {P}oisson cellular networks,'' \emph{IEEE Wireless Communications
  Letters}, vol.~7, no.~6, pp. 1074--1077, 2018.

\bibitem{SahaAfshangDhillon2020}
C.~Saha, M.~Afshang, and H.~S. Dhillon, ``Meta distribution of downlink {SIR}
  in a {P}oisson cluster process-based {HetNet} model,'' \emph{IEEE Wireless
  Communications Letters}, vol.~9, no.~12, pp. 2144--2148, 2020.

\bibitem{HadaviHaenggi2026MetaStats}
S.~Hadavi and M.~Haenggi, ``Meta distribution characterization by meta
  statistics and amorphous modeling,'' \emph{IEEE Transactions on Wireless
  Communications}, vol.~25, pp. 18\,685--18\,699, 2026.

\end{thebibliography}

\end{document}